\documentclass[oneside,12pt,reqno]{amsart}
\PassOptionsToPackage{natbib=true,maxbibnames=10}{biblatex}
\usepackage[utf8]{inputenc}
\usepackage{amstext}
\usepackage{amsthm}
\usepackage{esint}
\usepackage[hyperfootnotes=false]{hyperref}
\usepackage{comment, bm}
\usepackage[T1]{fontenc}
\usepackage{tikz}
\usepackage{tikz-3dplot}
\usetikzlibrary{patterns,patterns.meta}
\usepackage{xcolor}
\usepackage[dvipsnames]{xcolor}
\colorlet{wallcolor}{green!55!black}
\newcommand{\wallcol}{green}
\colorlet{bodycolor}{black!14}

\colorlet{regioncolor}{white}
\newcommand{\regioncol}{white}
\colorlet{regiondarkcolor}{black!35}

\colorlet{feasiblecolor}{orange}
\newcommand{\feasiblecol}{orange}
\colorlet{mechcolor}{blue}
\newcommand{\mechcol}{blue}
\colorlet{mechtwocolor}{cyan!85!black}
\newcommand{\mechtwocol}{light blue}
\colorlet{priorcolor}{red}
\newcommand{\priorcol}{red}

\tikzset{
  wallline/.style={very thick, draw=wallcolor},
  wallray/.style={very thick, dotted, draw=wallcolor},
  bodyfill/.style={fill=bodycolor},
  regionfill/.style={fill=regioncolor},
  regiondarkfill/.style={fill=regiondarkcolor},
  feasiblefill/.style={pattern={Dots[distance=4.5pt,radius=0.45pt]}, pattern color=feasiblecolor},
  feasibleline/.style={thin, draw=feasiblecolor!75!black},
  mechline/.style={thick, draw=mechcolor},
  mechray/.style={thick, densely dotted, draw=mechcolor},
  mechpoint/.style={fill=mechcolor, draw=mechcolor},
  mechtwopoint/.style={fill=mechtwocolor, draw=mechtwocolor},
  priorpoint/.style={fill=priorcolor, draw=priorcolor},
  removed/.style={pattern={Lines[angle=-45,distance=5pt,line width=0.4pt]}, pattern color=black!65},
  removedalt/.style={pattern={Lines[angle=45,distance=5pt,line width=0.4pt]}, pattern color=black!65},
}
\usepackage{tabularray}
\usepackage{enumitem}
\usepackage{amsmath}
\usepackage{ amssymb }
\usepackage{subcaption}
\usepackage{sgame}

\tikzset{
    mynode/.style={
        circle, draw, fill=black, inner sep=1.5pt
    }
}

\usepackage[
backend=biber,
style=authoryear,
pagetracker=false,%
uniquename = false]{biblatex}
\makeatletter
\theoremstyle{plain}
\newtheorem{thm}{\protect\theoremname}
\theoremstyle{definition}

\theoremstyle{definition}
\newtheorem{defn}{\protect\definitionname}
\theoremstyle{remark}

\theoremstyle{plain}
\newtheorem{prop}{\protect\propositionname}
\theoremstyle{plain}

\theoremstyle{plain}
\newtheorem{lem}{\protect\lemmaname}
\theoremstyle{plain}
\newtheorem{assumption}{\protect\assumptionname}
\theoremstyle{plain}

\providecommand{\U}[1]{\protect \rule{.1in}{.1in}}

\usepackage{bbold}

\DeclareMathOperator{\supp}{supp}
\DeclareMathOperator{\interior}{int}
\newcommand{\casename}{\ifcase\csname c@enumi\endcsname\or R\or A\or C\fi}
\newcommand{\propname}{\ifcase\csname c@enumi\endcsname\or W\or L\or M\fi}

\newcommand{\R}{\mathbb{R}}
\newcommand{\F}{\mathcal{F}}
\newcommand{\M}{\mathcal{M}}

\providecommand{\corollaryname}{Corollary}
\providecommand{\definitionname}{Definition}
\providecommand{\examplename}{Example}
\providecommand{\lemmaname}{Lemma}
\providecommand{\propositionname}{Proposition}
\providecommand{\remarkname}{Remark}

\makeatother

\providecommand{\corollaryname}{Corollary}
\providecommand{\definitionname}{Definition}
\providecommand{\examplename}{Example}
\providecommand{\lemmaname}{Lemma}
\providecommand{\propositionname}{Proposition}
\providecommand{\remarkname}{Remark}
\providecommand{\theoremname}{Theorem}
\providecommand{\assumptionname}{Assumption}
\providecommand{\conjecturename}{Conjecture}

\usepackage{setspace}
\usepackage[margin=1.25in]{geometry}

\allowdisplaybreaks
\setlist{nosep}
\begin{document}

\title{Mechanism design with a status quo game}
\author{Marcin Pęski}
\thanks{Department of Economics, University of Toronto. I gratefully acknowledge financial support from the Insight Grant of the Social Sciences and Humanities Research Council of Canada. 
Claude (Anthropic) was used in research and writing. I am responsible for any remaining errors.}
\date{\today}

\begin{abstract}
I study a mechanism design problem in which a rejection of the principal's offer leads to a status quo game whose payoffs depend on the beliefs about the agent's type. The principal evaluates a mechanism by the worst equilibrium of the induced accept--reject game and there is no revelation principle. Nevertheless, I show that often her problem reduces to a maximization over incentive compatible allocations subject to a new individual rationality constraint, which depends on the status quo payoffs at all beliefs. The reduction holds if, for example, the status quo game is played with a delay and the principal can offer its allocations without the delay. 
\end{abstract}

\maketitle

\section{Introduction}

This paper studies a mechanism design problem in which rejecting the principal's offer leads to a follow-up \emph{status quo game}. 
Examples of applications include private offers in markets with adverse selection (where a rejection of an offer takes the agent to a competitive market), litigation (rejection of a settlement leads to a trial), tax enforcement (rejection of an amnesty leads to an audit), labor disputes (where a rejection of mediation leads to a strike/lockout game), peace negotiations, and many others.%
\footnote{Markets with adverse selection: \citet{RothschildStiglitz76,VeigaWeyl16, Tirole12,PhilipponSkreta12}; litigation: \citet{Nalebuff87,KlementNeeman05}; tax enforcement: \citet{graetzreinganumwilde1986,GouldRablen20}; labor disputes: \citet{CramtonTracy92}; peace negotiations: \citet{FeyRamsay11,HornerMorelliSquintani15,MeirowitzMorelliRamsaySquintani19,Zheng19}.} A feature of such problems is that the choice to accept or reject is real, and rejection may happen on the equilibrium path.

In the model, the principal (she) offers an arbitrary mechanism to the agent (he).
The agent's decision to accept or reject typically reveals information about his type. The play in the mechanism after acceptance, and in the status quo game after a rejection, depends on the beliefs induced by this choice.
Because the agent's decision has a signalling aspect, the subsequent \emph{accept--reject game} may have multiple equilibria. 
I assume that the principal's goal is to maximize her expected payoff in the \emph{worst equilibrium}. This criterion 
delivers a payoff guarantee: the principal obtains at least this payoff whichever equilibrium is played. It is used in the full implementation literature and in the more recent literature on robustness to equilibrium selection.%
\footnote{The worst equilibrium payoff as a criterion is used, among others, in the following literatures: contracting with many agents \citep{segal2003,halaclipnowskirappoport2021}, information design \citep{bergemannmorris2019,mathevetperegotaneva2020,morrisoyamatakahashi2024}, and robust auction design \citep{bergemannbrooksmorris2017,brooksdu2021}. In \citet{Peski22}, a characterization of the worst equilibrium is a key step in showing that the equilibrium payoff is unique. A different worst case, over the designer's model of the environment and not over the equilibria of a known game, is the subject of the literature on robust mechanism design surveyed by \citet{carroll2019}.}

In the standard approach to mechanism design, the principal designs and controls the entire game and relies either on a recommendation of how to play or on implementation theory to select the preferred equilibrium. The mechanism is always accepted, hence it is played at the prior, and the revelation principle reduces the problem to finding an optimal incentive compatible (IC) allocation subject to an individual rationality (IR) constraint.%
\footnote{The selection and the replication argument are central to the revelation principle \citep{myerson_incentive_1979,myerson1982}, which identifies a mechanism with one of its equilibria.
The gap between this approach and full implementation \citep{maskin1999,jackson1991}, which requires that every equilibrium have the desired outcome, can be closed by invoking virtual implementation (\citealp{AbreuMatsushima92Incomplete}; see also \citealp{SerranoVohra01,SERRANO2005312}). However, these techniques require that the principal design the entire game, and hence they do not apply here.}
Instead, here, she controls neither the behavior in the status quo game, which may include other players, nor the agent's decision to accept or reject the offer, and the accept--reject game may have other equilibria, with lower payoffs for her. Because the beliefs after acceptance are determined in equilibrium, they may differ from the prior, and the revelation principle fails.

The main result of this paper (Theorem \ref{thm:delayed}) shows that, even without the revelation principle, the choice of mechanism reduces to an optimization over IC allocations subject to a new IR constraint. 
Throughout, I assume that the outcomes of the status quo game can be \emph{replicated} by the principal as part of her offer. Theorem \ref{thm:delayed} requires that she can do so with some slack. The leading case is a status quo game that is played with a delay after a rejection, and that the principal can offer, without the delay, as part of her mechanism.

In the standard approach, the IR constraint requires that the agent's payoff vector dominate his status quo payoffs at some belief, which the principal chooses as the belief that follows a rejection. In other words, the payoff vector must lie in the smallest upper set that contains all status quo payoffs for all beliefs (the latter are depicted as the \wallcol{} line in Figure \ref{fig:insurance}). The new IR constraint is more demanding, and it has two parts. First, the agent's payoff vector must lie above the upper surface of status quo payoffs (the region to the right of the \wallcol{} line). In particular, it may exclude a feasible IC payoff vector that every type prefers to the status quo game at the prior.
Second, some payoff vectors that are dominated by the agent's payoffs in an equilibrium of the status quo game at the prior (the NW-hatched area in Figure \ref{fig:insurance}) are excluded as well. For such a payoff vector, there is an equilibrium in which every type rejects the offer. This equilibrium does not hurt the principal if her payoff in it is high. Accordingly, the constraint is \emph{flexible}: she chooses a target payoff together with the allocation, and the constraint excludes the payoff vectors that are dominated by an equilibrium in which she earns less than the target. 
The constraint is justified by an existence result: every mechanism has an equilibrium in which either the principal earns no more than the target, or the agent's payoffs lie in the region that the constraint defines. Hence, a mechanism in which the principal earns more than the target in every equilibrium has an equilibrium with the agent's payoffs in the region.

The main result follows from an upper bound (Proposition \ref{prop:upper}) and a lower bound (Proposition \ref{prop:lower}) on the principal's guaranteed payoff, which hold for a general status quo game and have the same form, with different regions. The two bounds coincide under the assumption of Theorem \ref{thm:delayed}, which also covers unrestricted feasible payoff vectors, as when the agent's types are verifiable (freely or at cost). They also coincide if no payoff vector above the upper surface is dominated by a status quo payoff vector at any belief, as when the status quo game is an auction or a zero-sum game, in which case the optimum is approximated by menus.

\subsection{Example}\label{sub:intro example}

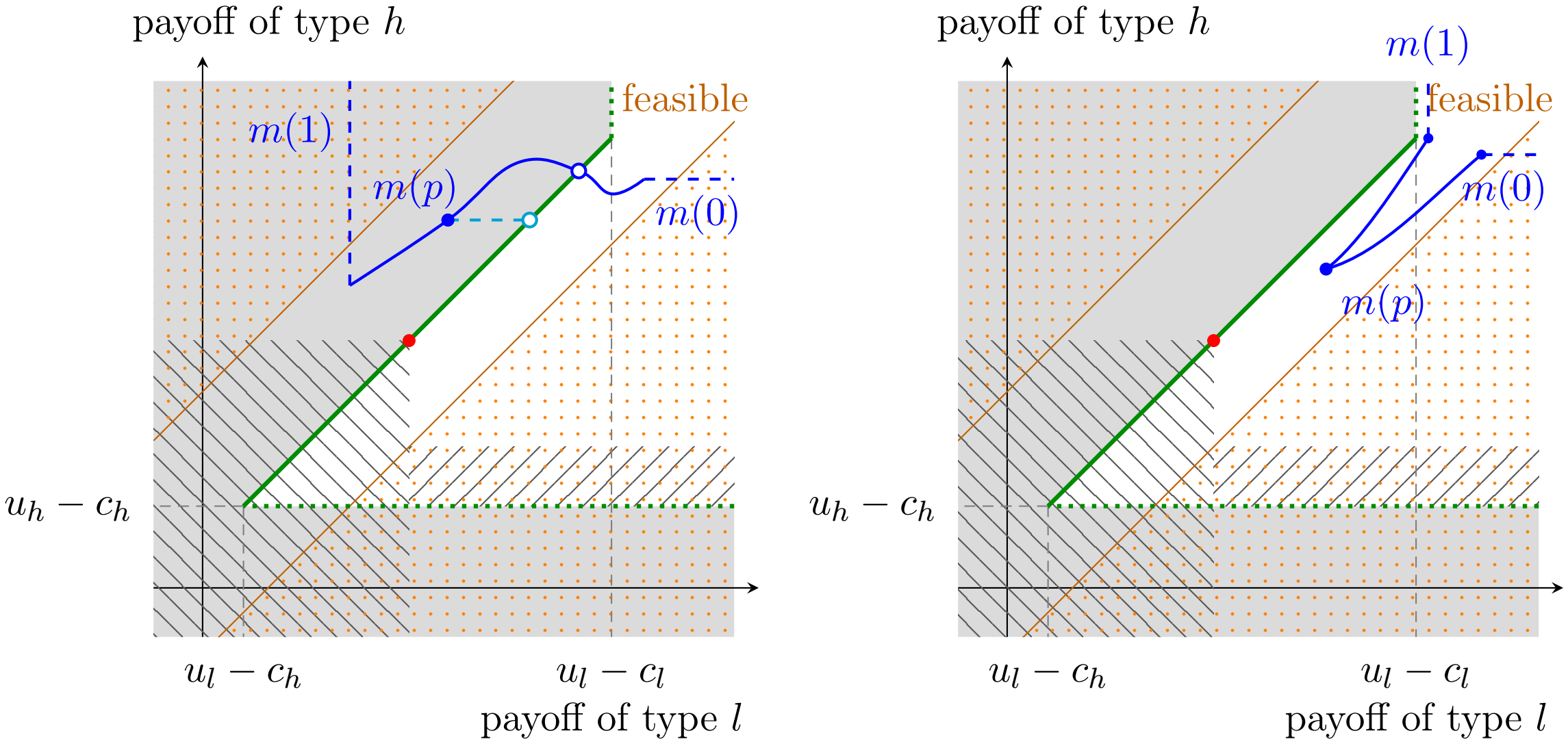
\begin{figure}[htbp]
\centering
\def\insurancebase{%
\fill[bodyfill] (-0.6,-0.6) -- (6.5,-0.6) -- (6.5,1.0) -- (0.5,1.0) -- (5.0,5.5) -- (5.0,6.2) -- (-0.6,6.2) -- cycle;
\fill[regionfill] (0.5,1.0) -- (6.5,1.0) -- (6.5,6.2) -- (5.0,6.2) -- (5.0,5.5) -- cycle;
\draw[->] (-0.6,0) -- (6.8,0);
\draw[->] (0,-0.6) -- (0,6.5);
\fill[removed] (-0.6,-0.6) rectangle (2.525,3.025);
\fill[removedalt] (2.525,1.0) rectangle (6.5,1.725);
\begin{scope}
\clip (-0.6,-0.6) rectangle (6.5,6.2);
\fill[feasiblefill, even odd rule] (-0.6,-0.6) rectangle (6.5,6.2) (-0.6,-1.4) -- (7.6,6.8) -- (4.4,6.8) -- (-0.6,1.8) -- cycle;
\draw[feasibleline] (-0.6,-1.4) -- (7.6,6.8);
\draw[feasibleline] (-0.6,1.8) -- (4.4,6.8);
\end{scope}
\node[feasiblecolor!75!black, font=\small] at (5.9,6.0) {feasible};
\node[below left, font=\small, yshift=-14pt] at (6.8,-0.6) {payoff of type $l$};
\node[above right, font=\small, xshift=-10pt] at (-0.6,6.5) {payoff of type $h$};
\draw[densely dashed, gray] (5.0,5.5) -- (5.0,-0.6);
\draw[densely dashed, gray] (0.5,1.0) -- (0.5,-0.6);
\draw[densely dashed, gray] (0.5,1.0) -- (-0.6,1.0);
\node[below, font=\small] at (5.0,-0.68) {$u_l-c_l$};
\node[below, font=\small] at (0.5,-0.68) {$u_l-c_h$};
\node[left, font=\small] at (-0.68,1.0) {$u_h-c_h$};
\draw[wallray] (6.5,1.0) -- (0.5,1.0);
\draw[wallline] (0.5,1.0) -- (5.0,5.5);
\draw[wallray] (5.0,5.5) -- (5.0,6.2);
\filldraw[priorpoint] (2.525,3.025) circle (2pt);
}
\begin{minipage}[b]{0.49\textwidth}\centering
\begin{tikzpicture}[scale=0.79,>=stealth]
\insurancebase
\draw[mechcolor, thick, dashed] (5.4,5.0) -- (6.5,5.0) node[pos=0.6, below, font=\small, mechcolor] {$m(0)$};
\draw[mechcolor, thick, dashed] (1.8,3.7) -- (1.8,6.2) node[pos=0.75, left, font=\small, mechcolor] {$m(1)$};
\draw[mechline] plot[smooth, tension=0.7] coordinates {(5.4,5.0) (5.0,4.82) (4.6,5.1) (3.85,5.2) (3.0,4.5) (1.8,3.7)};
\filldraw[mechpoint] (3.0,4.5) circle (2pt) node[above left, xshift=7pt, yshift=-1pt, font=\small, mechcolor] {$m(p)$};
\filldraw[fill=white, draw=mechcolor, thick] (4.6,5.1) circle (2.4pt);
\draw[mechtwocolor, thick, dashed] (3.0,4.5) -- (4.0,4.5);
\filldraw[mechpoint] (3.0,4.5) circle (2pt);
\filldraw[fill=white, draw=mechtwocolor, thick] (4.0,4.5) circle (2.4pt);
\end{tikzpicture}
\end{minipage}\hfill
\begin{minipage}[b]{0.49\textwidth}\centering
\begin{tikzpicture}[scale=0.79,>=stealth]
\insurancebase
\draw[mechline] (3.9,3.9) .. controls (4.6,4.1) and (5.2,4.8) .. (5.8,5.3);
\draw[mechline] (3.9,3.9) .. controls (4.3,4.2) and (4.75,4.9) .. (5.15,5.5);
\draw[mechcolor, thick, dashed] (5.8,5.3) -- (6.5,5.3) node[pos=0.4, below, font=\small, mechcolor] {$m(0)$};
\draw[mechcolor, thick, dashed] (5.15,5.5) -- (5.15,6.2) node[pos=1, above, font=\small, mechcolor] {$m(1)$};
\filldraw[mechpoint] (5.8,5.3) circle (1.5pt);
\filldraw[mechpoint] (5.15,5.5) circle (1.5pt);
\filldraw[mechpoint] (3.9,3.9) circle (2pt) node[below right, font=\small, mechcolor] {$m(p)$};
\end{tikzpicture}
\end{minipage}
\caption{Agent payoffs in the insurance example.}
\label{fig:insurance}
\end{figure}

An agent is in the market for insurance. The value $u_\theta$ of insurance to the agent and its cost $c_\theta$ to the insurer depend on his privately known risk type $\theta=l,h$, where I assume $c_l<c_h<u_l<u_h$.
In the status quo, competitive insurers sell a standard policy at the zero-profit premium. The premium never exceeds $c_h<u_l$, so both types acquire insurance in the market equilibrium at every belief. In equilibrium, the agent's payoffs depend on the market belief about his type. The prior probability of the low-risk type is $p$.
The agent's payoffs are illustrated in the left panel of Figure \ref{fig:insurance}. The \priorcol{} dot denotes the payoffs in the market equilibrium at the prior belief $p$. The \wallcol{} line represents the equilibrium payoffs at all other beliefs. The dotted \wallcol{} lines show the enhanced payoffs of the zero-probability types at degenerate beliefs.

An entrant, with access to both the current and new technologies, is able to implement a larger range of incentive compatible allocations. The agent's payoffs in those allocations, called the \emph{feasible} payoffs, are illustrated as the band between the \feasiblecol{} lines; the infeasible payoffs are marked with \feasiblecol{} dots.
The results of this paper imply that, no matter what mechanism is offered by the entrant, the accept--reject game has an equilibrium with payoffs in the \emph{IR region}: the white unhatched region of Figure \ref{fig:insurance} together with its boundary. The market payoffs at all beliefs lie in the interior of the band of feasible payoffs, so Theorem \ref{thm:delayed} applies, and the entrant's guaranteed payoff is the maximum of her payoff over all IC allocations with the agent's payoffs in that region.

To see the intuition, suppose that the entrant can sell the same policy together with a new service, such as faster claims handling, which is worth more than the market policy, and which is worth relatively more to the high-risk type, $u'_h-u_h>u'_l-u_l>0$. %
\footnote{To focus attention, I assume that the improvement is relatively small: $u'_\theta-u_\theta<\min\{p,1-p\}(c_h-c_l)$ for each $\theta$.}
She can offer the new service for a flat fee on top of the market premium. If the fee is not too high, there is an equilibrium in which both types of the agent accept the offer. The agent's payoffs in this equilibrium are denoted with the \mechcol{} dot $m(p)$. 
At the same time, there is another equilibrium in which all of the low-risk types as well as some of the high-risk types reject the entrant's offer and stay on the market; as the composition of the agents on the market changes, the market beliefs and the zero-profit premium adjust so that the high-risk types are indifferent and the low-risk types strictly prefer to stay on the market. In that equilibrium, the agent's payoffs (marked with the open \mechtwocol{} dot) lie on the boundary of the IR region.%
\footnote{Note that the D1 criterion of \citet{chokreps1987} and \citet{bankssobel1987} selects the second equilibrium. Indeed, the first equilibrium requires that, after a rejection, the market does not believe that the agent is the low-risk type. However, the low-risk type gains less from the new service than the high-risk type, so he rejects the offer at every premium at which the high-risk type does.}

Apart from flat fees, the entrant can rely on more complex mechanisms that also separate the types, or in which the allocation varies with the beliefs about the agent. 
The key technical step of the proof, the Crossing Lemma, shows that one of three cases holds: the payoff of the mechanism at some belief is dominated by the \priorcol{} dot, and there is an equilibrium in which every type rejects; the payoff at the prior lies in the IR region, and there is an equilibrium in which every type accepts; or the payoff curve of the mechanism and the status quo payoffs cross at beliefs that contain the prior in their convex hull. In the last case, there is an equilibrium in which some types accept and some reject. In the left panel of Figure \ref{fig:insurance}, the \mechcol{} curve shows the payoffs $m(q)$ of a mechanism at all beliefs $q$, with the flat-fee payoffs at the prior. The open \mechcol{} dot is the payoff of the mechanism at a belief $q^A<p$ and the market payoff at a belief $q^R>p$; in the corresponding equilibrium, $q^A$ and $q^R$ are the beliefs after, respectively, accepting and rejecting the offer.

The above argument shows that any mechanism induces an equilibrium with payoffs in the IR region. Conversely, I show that any strictly IC allocation with the agent's payoffs in the interior of the IR region is the unique equilibrium outcome of the accept--reject game at the prior $p$ for some mechanism $m$. In this example, any such allocation can be implemented by a simple two-element menu. For other status quo games, the mechanism may need to be more complex (Section \ref{sec:delayed} contains an example), and it guarantees the principal's payoff in every equilibrium; my construction is novel, but in the style of virtual implementation.
An example of payoffs of such a complex mechanism for all beliefs, including but not limited to the prior $p$, is illustrated with the \mechcol{} curve in the right panel of Figure \ref{fig:insurance}. 

The entrant's optimal policy can be found by optimizing over the IR region, and it depends on the details of her technology. 
For example, if the entrant has access to a screening test that allows her to charge the high-risk type a higher fee, then the agent's payoffs under the optimal policy lie on the segment below the \priorcol{} dot: the high-risk type obtains less than his status quo payoff at the prior.%
\footnote{The calculations for this example are in Online Appendix \ref{OA-app:online insurance}.}

\subsection{Literature}\label{sec:lit MD with game}

The closest literature studies the proposal of a mechanism when a rejection triggers a follow-up game and the participation constraints depend on what is learned from the disagreement.%
\footnote{In \citet{Jullien00}, the payoff after a rejection depends on the type, but not on the beliefs.}
\citet{CramtonPalfrey95} introduce the ratifiability refinement and show that a joint-monopoly cartel is not ratifiable. \citet{CelikPeters11} show that a rejection on the equilibrium path can enlarge the set of implementable payoffs. In these papers, the question is whether a given mechanism, or the best mechanism from some class, survives the participation stage in some equilibrium. In \citet{Tirole12} and \citet{PhilipponSkreta12}, a rejection of the offer leads to a competitive market, in which the payoffs depend on the beliefs about the agent. These two papers restrict the space of contracts; the equilibrium is selected by a refinement in the former, and the optimal contracts have a unique equilibrium in the latter. In contrast, I compute the designer's guaranteed payoff over all mechanisms and all equilibria of the accept--reject game, including those with partial rejection. Beliefs also matter in mechanism design with aftermarkets \citep{Dworczak20} and in sequential contracting \citep{CalzolariPavan06}, but in that work the follow-up game is played \emph{after} the mechanism (see also Section \ref{sec:acceptance continuation}).

Several papers give the designer an instrument that makes a rejection less informative: a mechanism that breaks down with small probability \citep{GerardiMyerson07,CorreiadaSilva20}, or a public signal released after a veto \citep{BalzerSchneider23}. Here, the principal has no instrument after a rejection.

The leading case of this paper, a status quo game played after a delay, is related to mechanism design with limited commitment \citep{BesterStrausz01,skreta_sequentially_2006,DovalSkreta22}, with three differences. First, in that literature, the principal does not commit to her behavior after the mechanism, so some of its outcomes, such as no trade, are followed by a further interaction at the updated beliefs; here, the acceptance of the offer ends the interaction (see also Section \ref{sec:acceptance continuation}). Second, that literature selects the equilibrium preferred by the principal. Third, the revelation principle fails in both settings, but for different reasons. There, the principal cannot commit not to use the information that the agent reveals, and a communication device may elicit information from the agent without revealing it to her \citep{BesterStrausz07}. Here, because the acceptance reveals information, the beliefs in the mechanism might differ from the prior, and they are determined in equilibrium.

Regarding the methodology, the analysis describes the mechanism and the status quo game by their equilibrium payoff correspondences on the space of beliefs, as in the analysis of repeated games with incomplete information \citep{AumannMaschler95,peski2014}. The agent's cheap talk after a rejection convexifies the set of beliefs at which a given payoff vector is a status quo payoff, as in the analysis of communication in \citet{forges1990} and \citet{aumannhart2003}. 

The Crossing Lemma is proven by a topological argument that relies on the invariance of the parity of the number of solutions along generic paths \citep{milnor1965}. In economics, parity arguments of this kind show that the number of equilibria of almost every finite game is odd (\citealp{lemkehowson1964} and \citealp{shapley1974} for two players; \citealp{wilson1971,harsanyi1973}), and that the number of equilibria of a regular exchange economy is odd, where the boundary behavior of excess demand plays the role of the boundary condition \citep{dierker1972,mascolell1985}. The degree of the projection from the graph of the equilibrium correspondence to the space of games is the basis of the analysis of strategic stability in \citet{kohlbergmertens1986}.

\medskip

Section \ref{sec:Model} contains the model. Section \ref{sec:bounds} discusses the Crossing Lemma and the upper and lower bounds. Section \ref{sec:characterization} discusses the scope of the exact characterization. Section \ref{sec:Conclusion} discusses extensions and relaxations of the assumptions. All proofs are in the Appendix, with some technical (and standard) steps in the Online Appendix. The Online Appendix also contains additional derivations, examples, and counterexamples.
\section{Model}\label{sec:Model}

The principal (she) and the agent (he) jointly decide on a social allocation $x \in X$. The environment is \emph{quasi-linear}:
\[
X=X_{0}\times\left\{ (\tau_{a},\tau_{p})\in\R^{2}:\tau_{a}+\tau_{p}\leq0\right\} ,
\]
where $X_{0}$ is a (bounded) polytope in a Euclidean space, and $\tau_{a}$ and $\tau_{p}$ are the transfers to the agent and to the principal. Money burning is allowed, and it is used in the implementation results.
The agent has a type $t$ from a finite set $T$. Let $p\in \Delta T$ be the principal's prior belief; I assume it has full support. The principal has no private information. The payoffs from the allocation $x=(x_{0},\tau_{a},\tau_{p})$ are $u(x,t)=u_{0}(x_{0},t)+\tau_{a}$ for the agent and $v(x,t)=v_{0}(x_{0},t)+\tau_{p}$ for the principal, where $u_{0}(\cdot,t)$ and $v_{0}(\cdot,t)$ are affine on $X_{0}$. In other words, I assume expected utility over lotteries over allocations. 

The principal offers a mechanism $m=(M_{P},M_{A},x_m)$, where $M_{P},M_{A}\subseteq M$ are finite sets of messages of the principal and the agent, and $x_m:M_{P}\times M_{A}\to X$ is an outcome function. The universe of messages $M$ is fixed and infinite.

The agent decides whether to accept or reject the offer; he also sends a cheap-talk message from $M$. Then the realization of a public randomization device is observed (the role of cheap talk and randomization is discussed in Section \ref{sec:cheap talk}). If the agent accepts, the mechanism is played and it determines the allocation. If he rejects, a \emph{status quo game} $g$ is played. In either case, the continuation is played at the posterior belief about the agent's type given the public history, which consists of the acceptance decision and the cheap-talk message. I refer to this extensive-form game as the \emph{accept--reject game}.

The solution concept is Perfect Bayesian Equilibrium: the posterior belief is a conditional distribution of the type given the public history, so that it is derived by Bayes' rule after every public history that occurs with positive probability and, on average, it is equal to the prior, there is no signalling what you don't know, and strategies are optimal given the beliefs. The principal's payoff is her expected payoff at the prior $p$.
Let $C(m,g)(p)$ be the set of equilibrium payoff vectors of the accept--reject game at the prior $p$. Given public randomization and a sufficiently rich cheap-talk message space, this set is nonempty and compact (Lemma \ref{OA-lem:limits} in the Online Appendix).
The status quo game remains fixed throughout the entire analysis.

In the \emph{mechanism design problem}, the principal chooses a mechanism $m$ to maximize her worst-case expected payoff. Let 
\[
  V(p)=\sup_{m}\min\left\{ v:(u,v)\in C(m,g)(p)\right\}
\]
be the value of the mechanism design problem at the prior $p$. The supremum is used because, typically, no mechanism attains the value of the problem.

\subsection{Environment}\label{sub:Environment}

A payoff vector $(u,v)\in \R^{T}\times\R$ consists of payoffs $u(t)$ for each of the agent types and an expected payoff $v$ for the principal. Let $\mathbb{1}=(1,1,\dots,1)\in\R^{T}$ be the vector of ones. Vectors in $\R^{T}$ are compared coordinatewise: $u\leq u'$ if $u(t)\leq u'(t)$ for each $t$, and $u<u'$ if $u(t)<u'(t)$ for each $t$. If $u\leq u'$, say that $u'$ \emph{dominates} $u$.

An \emph{allocation} is a mapping $\chi:T\rightarrow X$.
The allocation is \emph{incentive compatible} if $u\left(\chi\left(t\right),t\right)\geq u\left(\chi\left(s\right),t\right)$ for all types $t,s\in T$.
Let
\begin{align*}
\F(p)&=\left\{ \left(u\left(\chi(\cdot),\cdot\right),\sum_t p(t)v\left(\chi(t),t\right)\right):\chi\text{ is incentive compatible}\right\},\\
\F&=\left\{ u\in\R^{T}:(u,v)\in\F(p)\text{ for some }v\right\}
\end{align*}
be, respectively, the set of payoff vectors generated by incentive compatible allocations and its projection onto the agent's payoffs. An agent payoff vector is \emph{feasible} if it belongs to $\F$. The set $\F$ does not depend on $p$, because the belief enters $\F(p)$ only through the principal's expected payoff. The sets $\F(p)$ and $\F$ are convex and closed. 

I assume that $\F$ has nonempty interior. Nonempty interior holds under standard discernibility conditions on $X_{0}$ and the agent's payoffs.

For an agent payoff vector $u\in\R^{T}$ and a belief $q$, the value of the \emph{conditional problem} is
\[
v^{*}(u;q)=\max\left\{ v:(u,v)\in\F(q)\right\},
\]
with the convention that the maximum over the empty set is $-\infty$. This is the optimal payoff of a principal who must deliver $u$ to the agent and has access only to the allocations in $X$. The value is finite if and only if $u$ is feasible. The function $v^{*}(\cdot;q)$ is concave, and, because $X_{0}$ is a polytope, $v^{*}$ is continuous on $\F\times\Delta T$.

\subsection{Mechanisms}\label{sub:Mechanisms}

Each mechanism induces an equilibrium payoff correspondence $m:\Delta T \rightrightarrows \R^T\times \R$, where $m(p)\subseteq \F(p)$ is the set of equilibrium payoff vectors of the mechanism at the belief $p$ about the agent's type. The correspondence records only the payoffs of the agent and the principal. Because the message spaces are finite, $m$ is upper hemicontinuous (u.h.c.) with nonempty compact values. Because of public randomization, it is without loss of generality to assume that $m$ is also convex-valued. Let $\M$ be the set of correspondences $m$ with these properties and with $m(q)\subseteq\F(q)$ for each $q$. I refer to them as \emph{mechanism correspondences}. I typically say ``mechanism'' for both the game and the correspondence, and I use the same symbol $m$ for both. When this leads to ambiguity, ``mechanism'' means the game and ``mechanism correspondence'' means the correspondence. For $m\in\M$, the accept--reject game $C(m,g)$ is defined as above, with the continuation payoffs after an acceptance at the posterior $q$ drawn from $m(q)$. A \emph{continuous mechanism} is a continuous function $m:\Delta T\to\R^{T}\times\R$ such that $m(q)\in\F(q)$ for each $q$.

A mechanism correspondence $m\in\M$ is \emph{implementable} if it is the equilibrium payoff correspondence of some mechanism. It is \emph{virtually implementable} if there are implementable mechanism correspondences $m_n$ whose graphs approach the graph of $m$, that is, $\sup_{(q,y)\in\operatorname{graph}m_n}d\big((q,y),\operatorname{graph}m\big)\to0$. 

\setcounter{thm}{-1}
\begin{thm}[Virtual implementation]\label{thm:virtual}
Every continuous mechanism is virtually implementable.
\end{thm}

The proof is in Appendix \ref{app:virtual}. The main difficulty is the incentivized elicitation of the principal's belief. In the mechanism that implements it, both players report a belief. With high probability, the agent's belief report determines the menu, and his type report determines the choice from the menu. The agent pays a fine if the two belief reports are far apart. The principal burns a small amount given by a scoring rule for her report.\footnote{Although the result relies on standard techniques from implementation theory, I am not aware of a reference.}

It is convenient to extend the payoffs of the types that have zero probability.\footnote{This idea is useful in the application of the splitting lemma and, to the best of my knowledge, it originates from the repeated games literature (see \citealp{hart1985} and \citealp{aumannhart2003}).}
For a correspondence $m:\Delta T\rightrightarrows\R^{T}\times\R$, define its \emph{enhancement} $m^{e}$ by
\[
m^{e}(q)=\left\{ (u',v):(u,v)\in m(q),\ u'\geq u,\text{ and }u'(t)=u(t)\text{ for each }t\in\supp q\right\}.
\]

For a correspondence into $\R^{T}\times\R$, such as $m$, let $m_{a}(q)=\{u:(u,v)\in m(q)\text{ for some }v\}$ be the set of its agent payoff vectors at $q$.

\subsection{Status quo game}\label{sub:Status quo}\label{sub:revelation}\label{sub:conditional}

The status quo game is described by its equilibrium payoff correspondence $g:\Delta T\rightrightarrows\R^{T}\times\R$, where $g(q)$ is the set of equilibrium payoff vectors of the game played after a rejection at the belief $q$. Players other than the principal and the agent may participate in the status quo game (including competitive markets, as in the introduction); as with mechanisms, $g$ records only the payoffs of the agent and the principal. I assume that $g$ is u.h.c.\ with nonempty compact convex values (the latter due to public randomization). I write $g^{e}$ for the enhancement of $g$. 

In the benchmark model, I assume \emph{replicability}: $g(q)\subseteq\F(q)$ for each $q\in\Delta T$. This means that every equilibrium outcome of the status quo game can be replicated by an incentive compatible allocation in $X$ (see Section \ref{sec:irreplicable} for an extension).\footnote{The same assumption is made by \citet{BalzerSchneider23} (Assumption 1). It holds by construction in \citet{CelikPeters11} and \citet{Dequiedt06}, where an accepted mechanism can prescribe the play of the default game.}
The assumption implies that every equilibrium payoff vector of the accept--reject game is generated by an incentive compatible allocation, that is, $C(m,g)(p)\subseteq\F(p)$ for each $m\in\M$. Hence, in an equilibrium in which the agent's payoff vector is $u$, the principal's payoff is at most $v^{*}(u;p)$.

Let $\kappa>0$ be a bound on the payoffs of the status quo game: $|u(t)|\leq\kappa$ and $|v|\leq\kappa$ for each belief $q$, each $(u,v)\in g(q)$, and each type $t$. Let $u_{\max}\in\interior\F$ be a feasible agent payoff vector such that $u_{\max}(t)>\kappa$ for each $t$. This payoff vector strictly dominates all agent payoffs in $g$.

As an application of the splitting lemma, define the \emph{revelation closure} of $g$ as the correspondence $g^{r}:\Delta T\rightrightarrows\R^{T}\times\R$,
\begin{multline*}
g^{r}(q)=\Big\{ \big(u,\sum_{i}\lambda_{i}v_{i}\big):q=\sum_{i}\lambda_{i}q_{i}\text{ for some }\lambda_{i}\geq0\text{ and }\sum_{i}\lambda_{i}=1\\
\text{ and }(u,v_{i})\in g^{e}(q_{i})\text{ for each }i\Big\}.
\end{multline*}
Here, $\lambda_i$ is the probability of the message $i$. The formula guarantees that, for each $(u,v)\in g^r(q)$, there is an equilibrium cheap-talk strategy with continuation payoffs in $g$ and the expected payoffs $(u,v)$. Indeed, a type outside the support of $q_{i}$ does not send the message $i$, so his payoff $u(t)$ is not lower than his equilibrium payoff in the status quo game at $q_{i}$. For a type $t$ outside the support of $q$, who sends no message, $u(t)$ is an upper bound on his payoff after each message. 
Because the agent sends the cheap-talk message immediately before the status quo game, the expected payoffs that may follow a rejection at the posterior $q$ are exactly the elements of $g^{r}(q)$.

The analysis below is stated in terms of $g^{r}$. The correspondence $g^{r}$ contains $g$, has a closed graph and nonempty values, is enhanced, and is closed with respect to revelation of information, in the sense that $(g^{r})^{r}=g^{r}$ (Lemma \ref{OA-lem:closure} in the Online Appendix).
\section{Two bounds}\label{sec:bounds}\label{sec:upper bound}\label{sec:Payoff characterization}\label{sec:Mechanism Design}

This section derives an upper and a lower bound on the value $V(p)$. Section \ref{sub:crossing} states the Crossing Lemma, which is the main technical result of the paper. Section \ref{sub:body} defines the secure region of the status quo game and shows, using the Lemma, that every mechanism has an equilibrium in which the agent's payoff vector lies in the closure of the region. Section \ref{sub:modified} modifies the region with a target payoff of the principal and states the upper bound (Proposition \ref{prop:upper}). Section \ref{sec:lower bound} constructs, for each agent payoff vector $u$ in a smaller region, a continuous mechanism in which the principal's payoff in every equilibrium is at least the smaller of $v^{*}(u;p)$ and the target payoff, and states the lower bound (Proposition \ref{prop:lower}). The two bounds differ only in the region of the agent's payoff vectors.

\subsection{Crossing Lemma}\label{sub:crossing}

The Lemma concerns two objects. The first is a mechanism $m$ with its enhanced agent payoffs $m^{e}_{a}(q)$ at each belief $q$. The second is a region of payoff vectors together with a labelling of its boundary by beliefs. In the application, a point of the boundary is a payoff vector that the agent may receive after a rejection, and its labels are the beliefs at which he may receive it.

Recall that $\kappa$ is the bound on the payoffs of the status quo game (Section \ref{sub:Status quo}). A \emph{labelled wall} is a pair $(U,L)$, where $U\subseteq\R^{T}$ is an open set, and $L$ assigns a set of beliefs $L(u)\subseteq\Delta T$ to each point $u$ of the boundary $W=\partial U$, with the following two properties.
\begin{enumerate}[label=(\protect\propname)]
  \renewcommand{\theenumi}{(\propname)}
\item\label{w:region} The set $U$ contains every payoff vector above $\kappa\mathbb{1}$, and $u>-\kappa\mathbb{1}$ for each $u\in U$.
\item\label{w:labels} The correspondence $L$ has nonempty convex values and closed graph, and $q(t)=0$ whenever $q\in L(u)$ and $u(t)>\kappa$.
\end{enumerate}
The set $W$ is the \emph{wall}. Property \ref{w:region} says that the region contains all high payoff vectors and no low ones. Property \ref{w:labels} says that the labels of a wall point form a convex set, and that a type whose payoff at a wall point is higher than any payoff of the status quo game has probability zero under its labels. 

\begin{lem}[Crossing Lemma]\label{lem:Crossing}
Let $(U,L)$ be a labelled wall with the wall $W$, and let $m\in\M$. Then at least one of the following holds.
\begin{enumerate}[label=(\protect\casename)]
  \renewcommand{\theenumi}{(\casename)}
\item\label{cs:reject} There are $u\in W$ with $p\in L(u)$ and $w\in m^{e}_{a}(q^{A})$, for some belief $q^{A}$, such that $w\leq u$.
\item\label{cs:accept} There is $u\in m^{e}_{a}(p)\cap\operatorname{cl}U$.
\item\label{cs:cross} There are $u\in W$ and beliefs $q^{A}$ and $q^{R}$ such that $u\in m^{e}_{a}(q^{A})$, $q^{R}\in L(u)$, and $p$ is a convex combination of $q^{A}$ and $q^{R}$.
\end{enumerate}
\end{lem}

In words, either the mechanism has a payoff vector below a wall point labelled with the prior, or its payoff vector at the prior lies in the closure of the region, or its payoffs cross the wall at a point whose label lies on the opposite side of the prior from the belief at which the crossing occurs. In the application, the three alternatives are three kinds of equilibria of the accept--reject game: every type rejects, every type accepts, and the mechanism is accepted with the posterior $q^{A}$ and rejected with the posterior $q^{R}$.

For two types, the Lemma is illustrated in the left panel of Figure \ref{fig:insurance}. The \wallcol{} line is a wall, the label of each of its points is the market belief at which the agent receives these payoffs, and the \priorcol{} dot, the status quo payoff at $p$, is the only point with the label $p$. The \mechcol{} curve shows the payoffs of a mechanism, with dashed lines for the enhanced payoffs. 
As no point of the curve lies below the \priorcol{} dot, alternative \ref{cs:reject} fails. Since $m(p)$ lies outside the region, alternative \ref{cs:accept} fails. The horizontal arm of enhanced payoffs at $m^e(0)$ stretches to the right. The vertical \wallcol{} arm of the enhanced payoffs of the status quo game $g^e(1)$ stretches to the top. Because the payoffs in the mechanism never go below the \priorcol{} dot, there must be a crossing in the sense of alternative \ref{cs:cross}: the beliefs on the mechanism curve are below $p$, and the beliefs on the status quo wall are above $p$. 

The argument is more complicated with three or more types. The first step reduces the problem to a \emph{smooth model}: the mechanism is a smooth function $m$ from the interior of the simplex to the space of agent payoff vectors, the wall is a smooth hypersurface, each wall point $u$ has a single label $\ell(u)$, which is a smooth function of $u$, and $m(q)$ belongs to the region for each belief $q$ close to a face of the simplex. The reduction relies on the approximation theorem of \citet{cellina1969}.

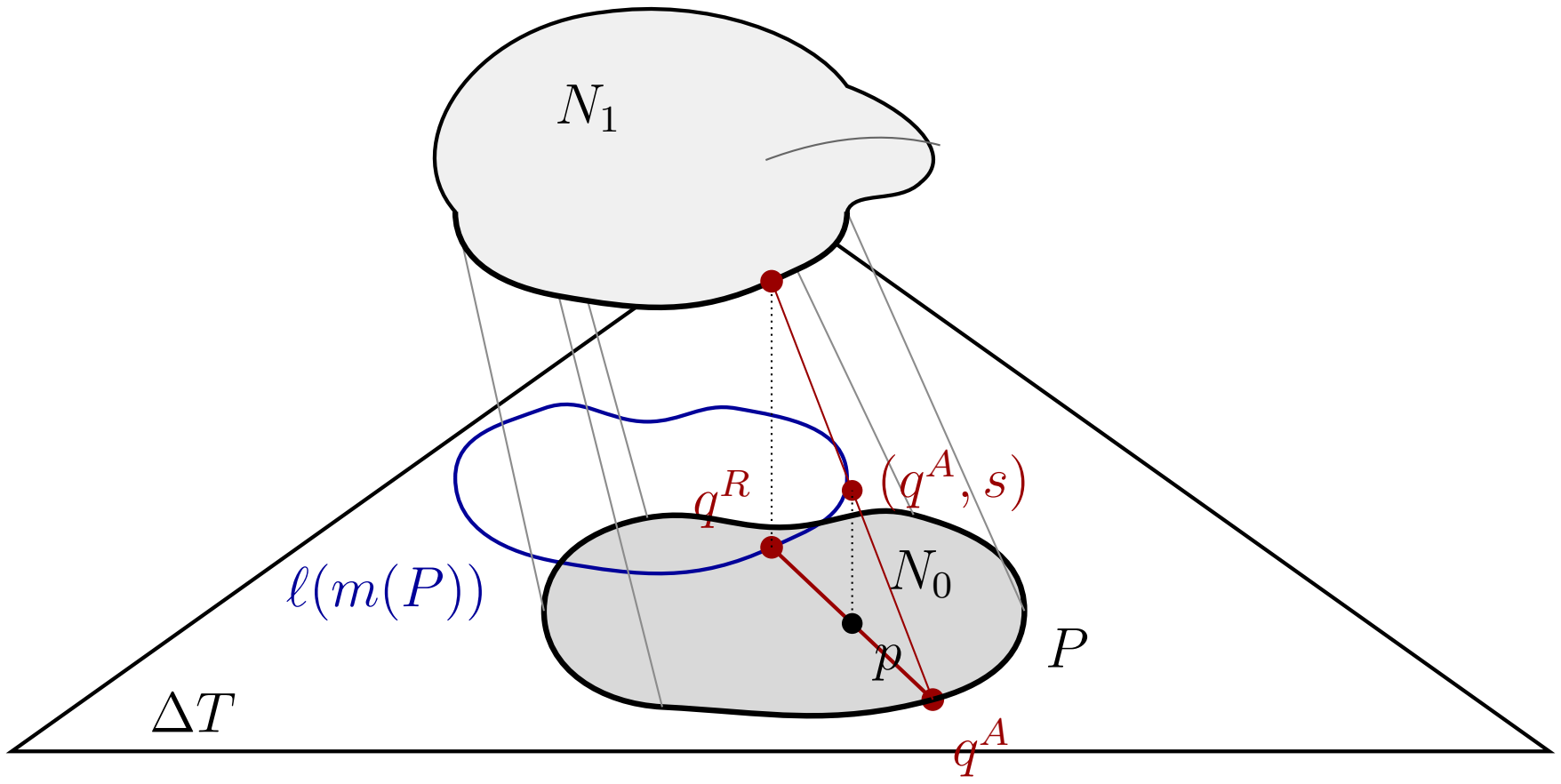
\begin{figure}[htb]
\centering
\begin{tikzpicture}[scale=1.1,>=stealth]
\draw[thick] (-5.2,-0.9) -- (5.2,-0.9) -- (0,2.8) -- cycle;
\def\Pcurve{(-1.6,0.05) to[out=-90,in=177] (-0.8,-0.6) to[out=-3,in=195] (1.03,-0.55)
  to[out=15,in=-90] (1.65,0.05) to[out=90,in=-15] (0.9,0.7) to[out=165,in=5] (0.1,0.62)
  to[out=185,in=10] (-0.9,0.68) to[out=190,in=90] (-1.6,0.05)}
\def\Lfront{(-2.2,0.95) to[out=-90,in=170] (-1.5,0.38) to[out=-10,in=205] (-0.06,0.48)
  to[out=25,in=-90] (0.45,0.95)}
\def\Lback{(0.45,0.95) to[out=90,in=-10] (-0.3,1.42) to[out=170,in=0] (-0.9,1.33)
  to[out=180,in=20] (-1.6,1.42) to[out=200,in=90] (-2.2,0.95)}
\node[above right] at (-4.4,-0.9) {$\Delta T$};
\fill[black!15] \Pcurve -- cycle;
\draw[mechcolor!60!black, thick] \Lfront \Lback;
\node[mechcolor!60!black, below left] at (-1.85,0.5) {$\ell(m(P))$};
\coordinate (qA) at (1.03,-0.55);
\coordinate (qR) at (-0.06,0.48);
\coordinate (p0) at (0.485,-0.035);
\draw[red!60!black, thick] (qA) -- (qR);
\filldraw[red!60!black] (qA) circle (2pt) node[below right] {$q^{A}$};
\filldraw[red!60!black] (qR) circle (2pt) node[above left] {$q^{R}$};
\fill (p0) circle (2pt);
\node[below right] at (0.5,-0.05) {$p$};
\draw[very thick] \Pcurve -- cycle;
\node at (0.95,0.3) {$N_{0}$};
\node[right] at (1.66,-0.2) {$P$};
\draw[black!45] (1.65,0.05) -- (0.45,2.75);
\draw[black!45] (0.9,0.7) -- (-0.3,3.22);
\draw[black!45] (-0.9,0.68) -- (-1.6,3.22);
\draw[black!45] (-1.6,0.05) -- (-2.2,2.75);
\draw[black!45] (-0.8,-0.6) -- (-1.5,2.18);
\draw[red!60!black] (qA) -- (-0.06,2.28);
\fill[red!60!black] (0.485,0.865) circle (2pt);
\node[red!60!black, right] at (0.52,0.93) {$(q^{A},s)$};
\draw[densely dotted] (p0) -- (0.485,0.865);
\draw[densely dotted] (qR) -- (-0.06,2.28);
\draw[very thick, dashed, yshift=1.8cm] \Lback;
\path[fill=black!6, draw=black, thick]
  (-2.2,2.75) .. controls (-2.6,3.2) and (-2.1,4.0) .. (-1.2,4.1)
  .. controls (-0.5,4.2) and (0.2,3.95) .. (0.45,3.6)
  .. controls (0.85,3.45) and (1.2,3.15) .. (0.95,2.95)
  .. controls (0.8,2.8) and (0.5,2.9) .. (0.45,2.75)
  to[out=-90,in=25] (-0.06,2.28) to[out=205,in=-10] (-1.5,2.18) to[out=170,in=-90] (-2.2,2.75) -- cycle;
\draw[black!60] (1.08,3.2) .. controls (0.7,3.3) and (0.3,3.25) .. (-0.1,3.1);
\draw[very thick, yshift=1.8cm] \Lfront;
\filldraw[red!60!black] (-0.06,2.28) circle (2pt);
\node at (-1.3,3.45) {$N_{1}$};
\end{tikzpicture}
\caption{The closed manifold in the proof of the Crossing Lemma with three types.}
\label{fig:sweep}
\end{figure}

In the second step, I construct a closed manifold of the same dimension as the simplex and map it into the simplex. The manifold is glued from three parts, shown in Figure \ref{fig:sweep}: 
\begin{itemize}
  \item The set $N_{0}=\{q:m(q)\notin U\}$ of beliefs at which the mechanism payoff lies outside the region, each mapped to itself. Beliefs \emph{not} in the image of $N_{0}$ correspond to alternative \ref{cs:accept}.
  \item The segments $P\times[0,1]$ from the beliefs $q$ on the boundary $P=\partial N_{0}$, at which $m(q)$ lies on the wall, to their labels, with $(q,s)$ mapped to $(1-s)q+s\ell(m(q))$. Each belief in the image of a segment corresponds to alternative \ref{cs:cross}.
  \item The set $N_{1}=\{(q,\tau):\tau\geq0,\ m(q)+\tau\mathbb{1}\in W\}$ of wall points $m(q)+\tau\mathbb{1}$ that lie above a mechanism payoff, each mapped to its label $\ell(m(q)+\tau\mathbb{1})$. Beliefs in the image of $N_{1}$ correspond to alternative \ref{cs:reject}.
\end{itemize}

By the theorem on the degree modulo two \citep{milnor1965}, the number of points of the manifold that are mapped to a generic belief has the same parity for all such beliefs. 
The manifold is compact and mapped into the interior of the simplex, so generic beliefs close to a face have no preimages, and the parity is even. 
If alternative \ref{cs:accept} fails, exactly one point of $N_{0}$ is mapped to $p$. If, additionally, alternative \ref{cs:reject} fails, no point of $N_{1}$ is mapped to $p$. The constant parity implies that $p$ must lie on an odd number of segments, which means that there is at least one crossing in the sense of alternative \ref{cs:cross} (here, for simplicity, I assume genericity of $p$). The details are in Appendix \ref{app:crossing}.

\subsection{Secure region}\label{sub:body}

Define the \emph{body} of the status quo game as the set
\[
B_{g}=\left\{ u\in\R^{T}:(u,v)\in g^{r}(q)\text{ for some }v\in\R\text{ and some }q\in\Delta T\right\}.
\]
The body is the set of agent payoff vectors that are (enhanced) equilibrium payoffs of the status quo game (with cheap talk) at some, not necessarily prior, belief $q$.

No element of the body is strictly above $u_{\max}$ and the orthant $U_{\max}=\{u\in\R^{T}:u>u_{\max}\}$ is disjoint from the body. The orthant is open and convex, hence connected. Define the \emph{secure region} $\mathcal{R}$ as the connected component of $\R^{T}\setminus B_{g}$ that contains $U_{\max}$. Neither this definition nor the definitions of the regions below depend on the choice of $u_{\max}$. The body is closed, so the secure region is open and its boundary lies in the body. 

Define the boundary of the secure region as the \emph{wall}, $W_{g}=\partial\mathcal{R}$. Because $W_{g}\subseteq B_{g}$, each point of the wall is an (enhanced) agent payoff vector of the status quo game at some belief.

In Figure \ref{fig:insurance}, the wall is denoted with the \wallcol{} line, where the dotted parts of the wall are the enhanced payoffs at the degenerate beliefs. The secure region is the \regioncol{} area on the side of the wall that contains the high payoff vectors.

The secure region has the following key property.

\begin{lem}[Wall Lemma]\label{thm:Wall Lemma}
For each $u\in\mathcal{R}$, there exists $w\in W_{g}$ such that $w\leq u$.
\end{lem}

In other words, each payoff vector in the secure region dominates some agent payoff vector of $g^{r}(q)$ at some belief $q$. Equivalently, the body separates the orthant $U_{\max}$ from the payoff vectors that do not dominate any payoff vector of the status quo game: every path from such a vector to $U_{\max}$ meets the body. The region is called secure because, as is shown below, a mechanism with a payoff vector in the region at the prior has an equilibrium in which every type accepts. The proof in Appendix \ref{app:wall} relies on an argument of the type used in proofs of the existence of equilibrium. 

I now define the labelled wall of the status quo game. The Wall Lemma implies that $\mathcal{R}$ satisfies property \ref{w:region}. Define the \emph{labelling} as $L_{g}(u)=\{q\in\Delta T:(u,v)\in g^{r}(q)\text{ for some }v\in\R\}$ for $u\in W_{g}$. Hence, $L_g(u)$ is the set of beliefs at which there exists an equilibrium of the status quo game with cheap talk in which the agent's payoff vector is $u$. Because of the availability of cheap talk, the set $L_{g}(u)$ is convex, property \ref{w:labels} holds, and the secure region with the labelling $L_{g}$ is a labelled wall $(\mathcal{R}, L_{g})$.

For the secure region with the labelling $L_{g}$, each alternative of the Crossing Lemma gives an equilibrium of $C(m,g)(p)$ in which the agent's payoff vector $u$ lies in the closure of $\mathcal{R}$. In alternative \ref{cs:reject}, every type rejects and receives the status quo payoffs $u$ at the prior; an acceptance is followed by the belief $q^{A}$ and the lower payoffs $w$. In alternative \ref{cs:accept}, every type accepts and receives $u$; a rejection is followed by a belief and status quo payoffs that are dominated by $u$, which exist by the Wall Lemma. In alternative \ref{cs:cross}, the mechanism is accepted with the posterior $q^{A}$ and rejected with the posterior $q^{R}$. Since the principal's payoff in an equilibrium with the agent's payoff vector $u$ is at most $v^{*}(u;p)$ (Section \ref{sub:conditional}), the Crossing Lemma implies that
\begin{equation}\label{eq:upper bound R}
V(p)\leq\sup_{u\in\operatorname{cl}\mathcal{R}}v^{*}(u;p).
\end{equation}

\subsection{Modified region and the upper bound}\label{sub:modified}

The bound \eqref{eq:upper bound R} can be tightened. Consider a payoff vector $u$ in the part of the secure region that is dominated by the agent payoffs of some equilibrium of the status quo game at $p$. Any mechanism that implements this payoff vector must also have an equilibrium in which the mechanism is rejected with probability one, and the agent's payoff vector is the one that dominates $u$. If the principal's payoff in that equilibrium is lower than $v^{*}(u;p)$, then $u$ should not be available in the computation of the upper bound.

To capture this idea, for $\bar{v}\in\R$, define
\[
D(p,\bar{v})=\left\{ u'\in\R^{T}:u'\leq u\text{ for some }(u,v_{0})\in g^{r}(p)\text{ with }v_{0}\leq \bar{v}\right\} ,
\]
the set of payoff vectors dominated by the agent payoffs of an equilibrium of the status quo game at $p$ in which the principal earns at most $\bar{v}$. Then, for each $\bar{v}<V(p)$, the value of the principal's problem $V(p)$ cannot be larger than the right-hand side of \eqref{eq:upper bound R} where the secure region $\mathcal{R}$ is replaced by its subset $\mathcal{R}\setminus D(p,\bar{v})$.

To see why, take a mechanism in which the principal's payoff is larger than $\bar{v}$ in every equilibrium; such a mechanism exists because $\bar{v}<V(p)$. No payoff vector of the mechanism, at any belief, belongs to $D(p,\bar{v})$. Otherwise, there is an equilibrium in which every type rejects and the principal's payoff is at most $\bar{v}$. The Crossing Lemma applies to the subset with any labelling that agrees with $L_g$ on the original wall and satisfies property \ref{w:labels} on the new part of the wall, which is contained in $D(p,\bar{v})$. Alternatives \ref{cs:reject} and \ref{cs:cross} cannot hold at a point of the new part, because each of them requires a payoff vector of the mechanism below that point, and such a vector belongs to $D(p,\bar{v})$. If one of the two alternatives holds at a point of the original wall, or if alternative \ref{cs:accept} holds, there is an equilibrium with the agent's payoff vector in the closure of the subset, as in Section \ref{sub:body}. The principal's payoff in this equilibrium is not larger than the modified right-hand side of \eqref{eq:upper bound R}.

The subset can be reduced further in two ways. First, the set $\mathcal{R}\setminus D(p,\bar{v})$ may have multiple connected components, and it can be replaced by the component that contains $U_{\max}$. Second, a mechanism cannot generate payoff vectors outside $\F$. If, for some $u$, every feasible vector below $u$ lies in $D(p,\bar{v})$, then a mechanism with a payoff vector below $u$ has a payoff vector in $D(p,\bar{v})$, exactly as if $u$ itself were in $D(p,\bar{v})$. The \emph{modified region} $\mathcal{R}(p,\bar{v})$ is defined by also excluding such vectors: it is the connected component of
\[
\left\{ u\in\R^{T}\setminus B_{g}:u\geq u'\text{ for some }u'\in\F\setminus D(p,\bar{v})\right\}
\]
that contains $U_{\max}$. Because $D(p,\bar{v})$ grows with $\bar{v}$, the region $\mathcal{R}(p,\bar{v})$ shrinks with $\bar{v}$. The argument above applies to the modified region without change: for each $\bar{v}<V(p)$, the value $V(p)$ is not larger than the highest payoff of the principal from an incentive compatible allocation with the agent's payoff vector in the closure of $\mathcal{R}(p,\bar{v})$.

In Figure \ref{fig:insurance}, two parts of the secure region are hatched: its intersection with $D(p,\bar{v})$ for $\bar{v}\geq0$ has NW hatching, and the payoff vectors that dominate only those feasible vectors that lie in $D(p,\bar{v})$ are hatched in the opposite direction. The modified region $\mathcal{R}(p,\bar{v})$ is the unhatched part of the \regioncol{} area.

\begin{prop}[Upper bound]\label{prop:upper}
\begin{equation}\label{eq:upper bound}
V(p)\leq\sup_{\bar{v}\in\R}\min\Big\{ \sup_{u\in\operatorname{cl}\mathcal{R}(p,\bar{v})}v^{*}(u;p),\,\bar{v}\Big\}.
\end{equation}
\end{prop}

The right-hand side is a two-step optimization problem. In the first step, the principal chooses a \emph{target payoff} $\bar{v}$. In the second step, she optimizes over incentive compatible allocations subject to the constraint that the agent's payoff vector lies in the closure of the modified region $\mathcal{R}(p,\bar{v})$. Her payoff is the smaller of the target payoff and the value of the second-step problem. 
The constraint of the second step can be interpreted as a \emph{flexible} individual rationality constraint. The choice of $\bar{v}$ involves a trade-off. Because the modified region shrinks with $\bar{v}$, a lower target payoff leads to a weaker constraint and a (weakly) higher value of the second-step problem. At the same time, the principal's payoff is not larger than the target payoff. Intuitively, and ignoring possible discontinuities, the bound is the target payoff at which the two cross.

The bound follows from the argument that precedes the Proposition. The details are in Appendix \ref{app:MDwC regular}.

\subsection{Lower bound}\label{sec:lower bound}

Next, I discuss the lower bound. I first make the (restrictive) assumption that every agent payoff vector is feasible, $\F=\R^{T}$ (Section \ref{sec:delayed}).

Take $u\in\mathcal{R}$ and consider a mechanism that implements the (feasible) payoffs $(u,v^{*}(u;p))$ at the prior $p$. By the Wall Lemma, the accept--reject game has an equilibrium in which every type accepts. 
I complete the definition of the mechanism so that there are no other equilibria in which some type accepts. The idea is to construct a continuous mechanism $m$ (Section \ref{sub:Mechanisms}) such that (i) $m(p)=(u,v^{*}(u;p))$; (ii) $m^{e}_{a}(q)\cap m^{e}_{a}(q')=\emptyset$ for any $q\neq q'$; and (iii) $m^{e}_{a}(q)\cap B_{g}=\emptyset$ for each $q$. 

In any equilibrium in which some type accepts, the agent's payoff vector belongs to $m^{e}_{a}(q)$ for each belief $q$ that follows an acceptance with positive probability. Property (ii) ensures that there is no further revelation of information upon acceptance. If, additionally, some type rejects, the agent's payoff vector belongs to the body, which contradicts (iii). Hence, every type accepts, the belief is $p$, and the agent's payoff vector is $u$. The payoff vectors with properties (i)--(iii) are found along a path from $u$ to $U_{\max}$, which exists because the secure region is open, connected, and contains $U_{\max}$. The construction is illustrated in the right panel of Figure \ref{fig:insurance}.

The mechanism may have equilibria in which every type rejects. If the path avoids $D(p,\bar{v})$, the principal's payoff in each such equilibrium is larger than $\bar{v}$. Hence, the principal's payoff in the mechanism is at least $\min\{v^{*}(u;p),\bar{v}\}$ in every equilibrium.

The path must consist of feasible payoff vectors. If $\F\neq\R^{T}$, such a path may fail to exist for some $u$ in the modified region. The \emph{attainable region} $\hat{\mathcal{R}}(p,\bar{v})$ is the connected component of $\interior\F\setminus\left(B_{g}\cup D(p,\bar{v})\right)$ that contains $u_{\max}$.

\begin{prop}[Lower bound]\label{prop:lower}
\[
V(p)\geq\sup_{\bar{v}\in\R}\min\Big\{ \sup_{u\in\hat{\mathcal{R}}(p,\bar{v})}v^{*}(u;p),\,\bar{v}\Big\}.
\]
\end{prop}

The definition of the attainable region ensures that one can find a continuous mechanism whose payoffs lie entirely within the feasible set. Hence, the above construction applies. The details are in Appendix \ref{app:MDwC regular}. 

The two bounds from Propositions \ref{prop:lower} and \ref{prop:upper} are values of two-step optimization problems of the same form, with similarly constructed domains of available agent payoff vectors. The difference between the domains reflects the structure of the two proofs. The lower bound is delivered by mechanisms, and the mechanism payoffs at each belief must stay inside $\F$. The upper bound is established by a separation argument in the space of all payoff vectors, and the argument uses paths and enhanced payoffs that may leave $\F$. 

\section{Exact characterization}\label{sec:characterization}\label{sec:examples}

This section discusses when the bounds of Propositions \ref{prop:upper} and \ref{prop:lower} coincide. 
The idea follows from the characterization of the two bounds. Note first that the attainable region is contained in the modified region, $\hat{\mathcal{R}}(p,\bar{v})\subseteq\interior\F\cap\mathcal{R}(p,\bar{v})$. Because $v^{*}(u;p)=-\infty$ for $u\notin\F$ and $v^{*}(\cdot;p)$ is continuous on $\F$ (Section \ref{sub:Environment}), the bounds of Propositions \ref{prop:upper} and \ref{prop:lower} coincide if
\begin{equation}\label{eq:regions coincide}
\operatorname{cl}\mathcal{R}(p,\bar{v})\cap\F\subseteq\operatorname{cl}\hat{\mathcal{R}}(p,\bar{v})\text{ for each }\bar{v}\in\R.
\end{equation}
The condition is verified in Sections \ref{sec:delayed} and \ref{sec:nondominance} to establish a full characterization of the principal's problem. Section \ref{sec:gap example} presents an example in which the two sets differ.

\subsection{Delayed status quo}\label{sec:delayed}\label{sec:Special cases}

The first assumption says that the agent's payoffs in the status quo game are contained in the feasible set, with some slack. 

\begin{assumption}[Interior status quo payoffs]\label{ass:interior}
$\bigcup_{q\in\Delta T}g_{a}(q)\subseteq\interior\F$.
\end{assumption}

An example is a status quo game that the principal can offer as a mechanism herself, and that is played with a delay if her offer is rejected. To be precise, suppose that
(a) there are $\delta\in(0,1)$ and $g'\in\M$ such that $g(q)=\{(\delta u,\delta v):(u,v)\in g'(q)\}$ for each $q\in\Delta T$, and (b) $0\in\interior\F$.
Then, Assumption \ref{ass:interior} holds: because $\F$ is convex and $0\in\interior\F$, the point $\delta u=\delta u+(1-\delta)0$ lies in $\interior\F$ for each $u\in\F$.

Another example is an environment that places no restriction on the agent's payoff vectors:
$\F=\R^{T}$. 
Such an environment is outside of the model with a bounded $X_{0}$, but the extension is straightforward. The condition holds, for example, if the agent's types are statistically identifiable: there is a technology, costless or costly, that generates an informative signal about the agent's type.%
\footnote{Suppose that an allocation specifies transfers that depend on a signal $s\in S$, which is drawn from a distribution $\sigma(t)\in\Delta S$ that depends on the agent's type, and that $\sigma$ satisfies \emph{convex independence}: $\sigma(t)\notin\operatorname{conv}\{\sigma(t'):t'\neq t\}$ for each $t$ (see \citealp{cremer_full_1988,riordansappington1988}). Then, each type's report can be made strictly optimal by a signal-contingent transfer with zero expected value for the truthful type, and $\F=\R^{T}$. If the signal is costly, it can be used with a vanishing probability, and the same argument applies to the agent's expected payoff vector.}

\begin{thm}\label{thm:delayed}\label{prop:delayed}
Suppose that Assumption \ref{ass:interior} holds. Then,
\begin{equation}\label{eq:exact}
V(p)=\sup_{\bar{v}\in\R}\min\Big\{ \sup_{u\in\mathcal{R}(p,\bar{v})}v^{*}(u;p),\,\bar{v}\Big\}.
\end{equation}
\end{thm}

The value of the mechanism design problem with interior status quo payoffs is equal to the value of the two-step problem with flexible individual rationality of Section \ref{sub:modified}. 

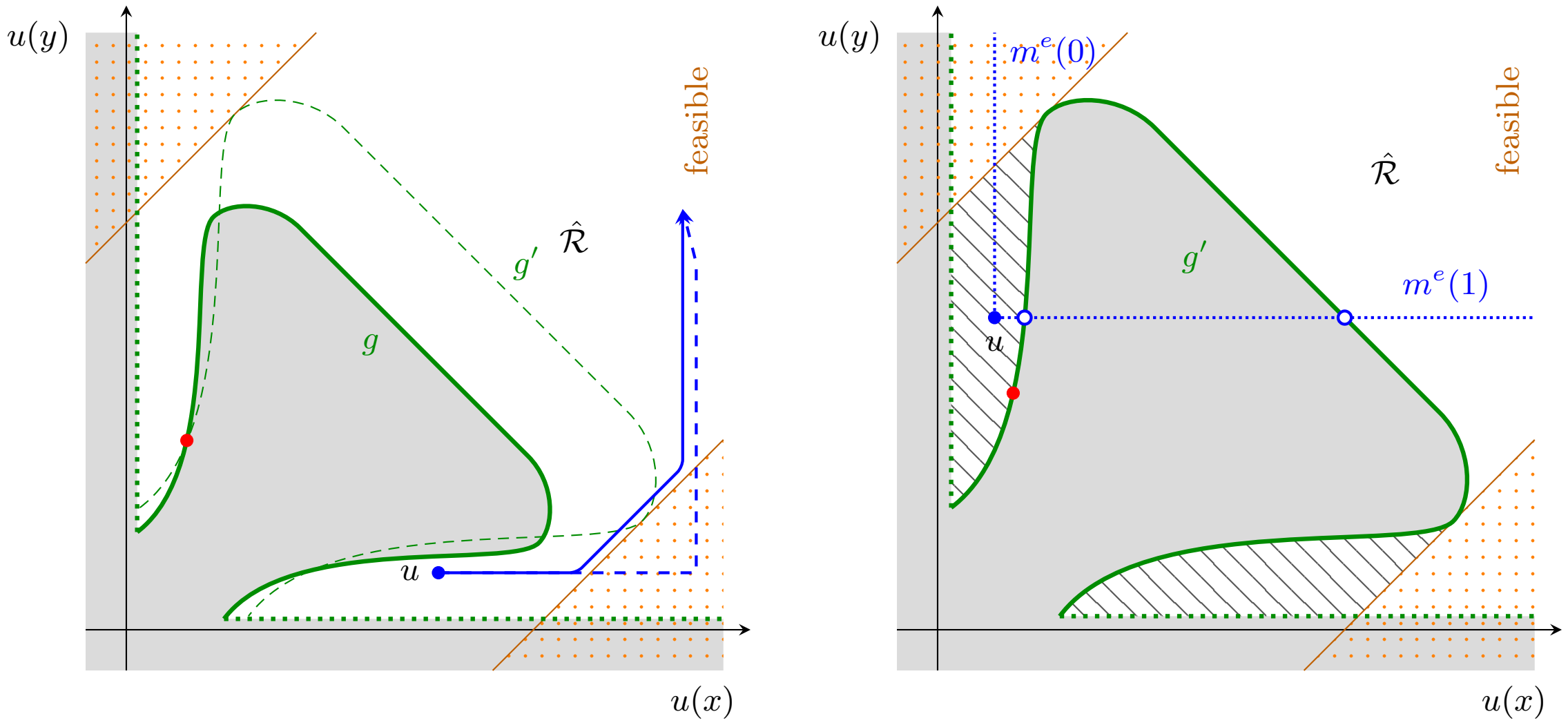
\begin{figure}[htbp]
\centering
\def\gprimecurve{(0.1,0.9) .. controls (0.9,1.5) and (0.55,3.55) .. (0.8,3.8)
 .. controls (0.95,3.95) and (1.35,3.95) .. (1.6,3.7) -- (3.7,1.6)
 .. controls (3.95,1.35) and (3.95,0.95) .. (3.8,0.8)
 .. controls (3.55,0.55) and (1.5,0.9) .. (0.9,0.1)}
\def\gcurve{(0.08,0.72) .. controls (0.72,1.2) and (0.44,2.84) .. (0.64,3.04)
 .. controls (0.76,3.16) and (1.08,3.16) .. (1.28,2.96) -- (2.96,1.28)
 .. controls (3.16,1.08) and (3.16,0.76) .. (3.04,0.64)
 .. controls (2.84,0.44) and (1.2,0.72) .. (0.72,0.08)}
\def\envelope{(-0.3,-0.3) -- (2.7,-0.3) -- (4.4,1.4) -- (4.4,4.4) -- (1.4,4.4) -- (-0.3,2.7) -- cycle}
\def\delayedaxes{%
\draw[->] (-0.3,0) -- (4.6,0);
\draw[->] (0,-0.3) -- (0,4.6);
\node[below left,font=\scriptsize] at (4.6,-0.3) {$u(x)$};
\node[below left,font=\scriptsize] at (-0.3,4.6) {$u(y)$};
\fill[feasiblefill, even odd rule] (-0.3,-0.3) rectangle (4.4,4.4) \envelope;
\draw[feasibleline] (2.7,-0.3) -- (4.4,1.4);
\draw[feasibleline] (1.4,4.4) -- (-0.3,2.7);
\node[font=\scriptsize,feasiblecolor!75!black,rotate=90] at (4.2,3.75) {feasible};}
\begin{minipage}[b]{0.49\textwidth}\centering
\begin{tikzpicture}[x=1.3cm,y=1.3cm,>=stealth]
\fill[bodyfill] (-0.3,4.4) -- (0.08,4.4) -- \gcurve -- (4.4,0.08) -- (4.4,-0.3) -- (-0.3,-0.3) -- cycle;
\delayedaxes
\draw[thin,densely dashed,draw=wallcolor] \gprimecurve;
\node[font=\scriptsize,wallcolor] at (2.95,2.7) {$g'$};
\draw[wallline] \gcurve;
\draw[wallray] (0.08,0.72) -- (0.08,4.4);
\draw[wallray] (0.72,0.08) -- (4.4,0.08);
\node[font=\scriptsize,wallcolor] at (1.8,2.1) {$g$};
\draw[thick,dashed,mechcolor,->] (2.3,0.42) -- (4.2,0.42) -- (4.2,2.7) -- (4.1,3.1);
\draw[thick,mechcolor,rounded corners=2pt,->] (2.3,0.42) -- (3.32,0.42) -- (4.1,1.2) -- (4.1,3.1);
\filldraw[mechpoint] (2.3,0.42) circle (1.6pt) node[left,font=\scriptsize,xshift=-1pt] {$u$};
\filldraw[priorpoint] (0.446,1.395) circle (1.6pt);
\node[font=\scriptsize] at (3.3,2.9) {$\hat{\mathcal{R}}$};
\end{tikzpicture}
\end{minipage}\hfill
\begin{minipage}[b]{0.49\textwidth}\centering
\begin{tikzpicture}[x=1.3cm,y=1.3cm,>=stealth]
\fill[bodyfill] (-0.3,4.4) -- (0.1,4.4) -- \gprimecurve -- (4.4,0.1) -- (4.4,-0.3) -- (-0.3,-0.3) -- cycle;
\fill[removed] (0.1,0.9) .. controls (0.9,1.5) and (0.55,3.55) .. (0.8,3.8) -- (0.1,3.1) -- cycle;
\fill[removed] (0.9,0.1) .. controls (1.5,0.9) and (3.55,0.55) .. (3.8,0.8) -- (3.1,0.1) -- cycle;
\delayedaxes
\draw[wallline] \gprimecurve;
\draw[wallray] (0.1,0.9) -- (0.1,4.4);
\draw[wallray] (0.9,0.1) -- (4.4,0.1);
\node[font=\scriptsize,wallcolor] at (1.9,2.75) {$g'$};
\draw[mechray] (0.42,2.3) -- (0.42,4.4);
\draw[mechray] (0.42,2.3) -- (4.4,2.3);
\filldraw[mechpoint] (0.42,2.3) circle (1.6pt) node[below,font=\scriptsize,yshift=-1pt] {$u$};
\node[font=\scriptsize,mechcolor,right] at (0.42,4.25) {$m^{e}(0)$};
\node[font=\scriptsize,mechcolor,above] at (3.75,2.3) {$m^{e}(1)$};
\draw[thick,mechcolor,fill=white] (0.641,2.3) circle (1.8pt);
\draw[thick,mechcolor,fill=white] (3.0,2.3) circle (1.8pt);
\filldraw[priorpoint] (0.557,1.744) circle (1.6pt);
\node[font=\scriptsize] at (3.3,3.4) {$\hat{\mathcal{R}}$};
\end{tikzpicture}
\end{minipage}
\caption{Delayed status quo (left) and a gap between the bounds (right).}
\label{fig:interior}
\end{figure}

The proof in Appendix \ref{app:delayed} shows that Assumption \ref{ass:interior} implies condition \eqref{eq:regions coincide}. The left panel of Figure \ref{fig:interior} illustrates the role of the Assumption in a two-type example. The status quo game $g$ (the solid \wallcol{} line) is a game $g'$ (dashed) with discounted payoffs. 

Suppose that the payoff vector $u$ belongs to the modified region. Hence, it is connected to the orthant $U_{\max}$ by a path that avoids the body (dashed). In general, the path may leave the set of feasible payoffs $\F$, and it cannot be used in the construction of a continuous mechanism. Because the status quo payoffs do not touch the boundary of $\F$, I show that the path can be projected onto the set of feasible payoffs in a way that keeps avoiding the body. (The projection maps each payoff vector $u'$ outside the feasible set to the largest feasible vector that is dominated by $u'$, if such a vector exists.) The projected path goes from $u$ to the feasible payoff vectors above $u_{\max}$ (solid) inside the feasible set. Hence, $u$ belongs to the attainable region $\hat{\mathcal{R}}$.

The left panel also illustrates a situation in which menus are not sufficient to implement all agent payoff vectors in the attainable region. Suppose that the status quo payoff vector at the prior is the \priorcol{} dot and that all points of the \wallcol{} curve to the right of the \priorcol{} dot are status quo payoffs for beliefs $q>p$. Consider a menu with the payoff vector $u$ at every belief. Its vertical enhanced arm, which corresponds to the acceptance belief $0$, meets this part of the curve, and so there is an equilibrium with a partial rejection. The same argument applies to each payoff vector in the region between the curve and its horizontal enhanced arm. If the optimal policy is in this region, the only way to implement it is through a belief-dependent mechanism. 

\subsection{Nondominance}\label{sec:nondominance}

The next assumption says that the secure region is an upper set:

\begin{assumption}[Nondominance]\label{ass:upper set}
For each $u\in\mathcal{R}$ and $u'\in\R^{T}$, if $u'\geq u$, then $u'\in\mathcal{R}$.
\end{assumption}

Under Nondominance, no element of the body dominates an element of the secure region, and the wall is the (interim) Pareto frontier of the agent's payoffs in the status quo game.

An example is a zero-sum status quo game that an agent plays against another opponent (possibly, the principal). For a mixed strategy $\pi$ of the opponent, let $U(\pi)(t)$ be the payoff of type $t$ from a best response to $\pi$, and let $C=\{w\in\R^{T}:w\geq U(\pi)\text{ for some }\pi\}$.
\footnote{If the opponent has private types, her pure strategy is a mapping from her types into actions.} 
The function $U$ is convex, so the set $C$ is convex, and it is an upper set. At the belief $q$, the opponent minimizes $q\cdot U(\pi)$. Hence, a payoff vector belongs to the body if and only if it minimizes $q\cdot w$ over $w\in C$ for some belief $q$, that is, if and only if it lies on the boundary of $C$. The secure region is the interior of $C$, which is an upper set.

Auctions are another class of examples. Suppose that the agent's type is his valuation of a good, that the status quo game is an auction in which the agent competes with other bidders with independent private valuations, and that the other bidders observe that the agent has rejected the principal's offer. In a second-price auction in which the bidders use their dominant strategies, the agent's payoff vector $u^{*}$ does not depend on the belief $q$ of the other bidders about his valuation. In a first-price auction, the equilibrium payoffs depend on $q$, but there is a payoff vector $u^{*}$ such that, at each belief $q$, each equilibrium payoff vector $w$ of the agent satisfies $w\geq u^{*}$, with equality for at least one type in the support of $q$ and equality for all types for some (limit) belief (for example, \citealp{MaskinRiley00}). In both cases, the secure region is $\{u:u(t)>u^{*}(t)\text{ for each }t\}$, which is an upper set.%
\footnote{In the first-price auction, no bid exceeds the bidder's valuation, and $u^{*}(t)=\max_{b}(t-b)F(b)$, where $F$ is the distribution of the highest valuation among the other bidders, is the payoff of type $t$ from a best response to the other bidders bidding their valuations; the equality holds for the type that makes the lowest bid. In both cases, each element of the body is a payoff vector $u\geq u^{*}$ such that $u(t)=u^{*}(t)$ for some type $t$, and the body contains all such vectors, because each line $\{u+r\mathbb{1}:r\in\R\}$ contains an element of the body.}

\begin{thm}\label{thm:MDwC monotonic}
Suppose that Assumption \ref{ass:upper set} holds. Then,
\begin{equation}\label{eq:MD Nondominance}
V(p)=\sup_{u\in\operatorname{cl}\mathcal{R}}v^{*}(u;p).
\end{equation}
\end{thm}

The proof is in Appendix \ref{app:nondominance}. Relative to Theorem \ref{thm:delayed}, there are two simplifications. First, the target payoff $\bar{v}$ disappears, because the sets $D(p,\bar{v})$ do not meet the secure region. Second, the mechanism does not depend on the belief: as the payoffs in the secure region are not dominated, a menu that implements an associated allocation is accepted with probability $1$ in every equilibrium.

\subsection{Example: a gap between the bounds}\label{sec:gap example}

The following example shows that the lower bound of Proposition \ref{prop:lower} is not tight in general. There are two types, $x$ and $y$; a payoff vector is $u=(u(x),u(y))$, and a belief $q\in[0,1]$ is the probability of $y$. The environment is the band $\F=\{u:|u(x)-u(y)|\leq3\}$. The status quo game is the game $g'$ of Section \ref{sec:delayed}, without the delay (the right panel of Figure \ref{fig:interior}). The agent's payoff vector moves continuously along the \wallcol{} curve, from its end next to the vertical axis at $q=0$ to its end next to the horizontal axis at $q=1$. The curve is tangent to the boundary of $\F$ at two points. The status quo payoff vector at the prior $p$ is the \priorcol{} dot.
The part of the curve between the two tangency points cuts $\F$ in two. The part of $\F$ above the curve is the attainable region $\hat{\mathcal{R}}$. The two hatched wedges belong to the secure region, because each of them is connected to $U_{\max}$ by a path that avoids the body, like the dashed path in the left panel, but every such path leaves $\F$. 

Consider a payoff vector $u$ that lies in the left wedge. The right panel shows a menu (\mechcol) that implements the payoff vector $u$ in every equilibrium. By the Wall Lemma, there is an equilibrium in which every type accepts. There is no equilibrium in which every type rejects, because the status quo payoff of type $y$ at the prior is lower than $u(y)$. There is no equilibrium with a partial rejection either: the vertical enhanced arm does not meet the body, and the horizontal arm, which corresponds to the acceptance belief $1$, meets the body at status quo payoffs at beliefs larger than $p$. Hence, the principal can guarantee $v^{*}(u;p)$. If the supremum of $v^{*}(\cdot;p)$ over such vectors $u$ is higher than its supremum over $\hat{\mathcal{R}}$, the value is strictly higher than the lower bound of Proposition \ref{prop:lower}.
\section{Comments and conclusions}\label{sec:Conclusion}\label{sec:open issues}

\subsection{Quasi-linear payoffs}\label{sec:quasi-linear}

The model assumes that the payoffs are quasi-linear and that each player can burn money. The assumption is used in the proof of Theorem \ref{thm:virtual}, where the agent pays a fine if his report of the belief differs from the report of the principal, and the principal pays according to a scoring rule.%
\footnote{Quasi-linearity is used in other places as well, where it ensures that the range of feasible payoffs is sufficiently large relative to the payoffs of the status quo game.}

Without the assumption, the Theorem may fail. Suppose that $X$ is compact and that the players are in pure conflict, $v=-u$. In such a case, all implementable mechanisms have a body that satisfies the Nondominance assumption (see the discussion of the zero-sum case in Section \ref{sec:nondominance}), which means that functions along which the payoffs of all types change in the same direction are not virtually implementable (Section \ref{OA-app:online quasi-linear} of the Online Appendix).

The assumption can be weakened in two ways. In each case, $X$ is compact, and Theorem \ref{thm:virtual} holds with small changes in the definitions; the details are in Section \ref{OA-app:online quasi-linear} of the Online Appendix. First, it is enough that the agent can burn money: $X=X_{0}\times[0,B]$, $u(x,t)=u_{0}(x_{0},t)-\beta$, and $v(x,t)=v_{0}(x_{0},t)$ for $x=(x_{0},\beta)$, where $B$ is larger than the difference between any two values of $u_{0}$, and $v_{0}(\cdot,t)$ is not constant for any type $t$. Then each continuous mechanism with payoffs from allocations in $X_{0}$ is virtually implementable. The agent burns the fine, and the principal's report is scored by a small change of the allocation. Second, the mechanism may have a third player, a \emph{mediator}, who has the same beliefs about the agent as the principal, has no preferences over $X_{0}$, and receives a small transfer from the principal. The mediator reports the belief, the report determines the allocation, and the transfer is a scoring rule for the report. In this case, no large fine is needed, and the transfer can be small. This may be relevant for environments with limited liability.

\subsection{Cheap talk and randomization}\label{sec:cheap talk}
In the model, the agent sends a cheap-talk message together with his decision, and the players then observe an outcome of public randomization. Both devices play a role in the proof of the upper bound, through the Crossing Lemma. The randomization ensures that the mechanism and the status quo game have convex values, so the mechanism is approximated by continuous functions (via Cellina's theorem). The cheap talk ensures that the set of labels $L_{g}(u)$ is effectively convex, so the limit of the beliefs after rejection in the approximating crossings is a label of $u$. Without cheap talk, the upper bound may fail: Section \ref{OA-app:online no cheap talk} of the Online Appendix describes a status quo game and a mechanism such that the agent's payoff vector in the unique equilibrium outcome lies outside the closure of the secure region.

The order matters. Because $g^{r}$ need not be convex-valued, a public randomization before the cheap talk would change the equilibrium correspondence. Further rounds, each ending with cheap talk, expand the set of status quo payoffs and decrease the principal's upper bound. Alternating rounds need not stabilize at any finite stage \citep{forges1984,aumannhart1986,forges1990}; a solution concept that is both convex-valued and closed with respect to revelation requires a communication device, as in the communication equilibrium of \citet{forges1986}.

\subsection{The best equilibrium}\label{sec:best equilibrium}

The principal of this paper evaluates a mechanism by its worst equilibrium. Suppose instead that she can select the equilibrium of the accept--reject game, and let $\overline{V}(p)$ be the supremum, over mechanisms, of her highest equilibrium payoff. Then, a straightforward argument shows that
\begin{equation}\label{eq:best equilibrium}
\overline{V}(p)=\max_{u\in\F:u\geq w\text{ for some }w\in B_{g}} v^{*}(u;p).
\end{equation}
In other words, the principal maximizes over IC allocations subject to the constraint that the agent's payoffs dominate some status quo payoffs for some belief. 

The comparison with the worst equilibrium is a comparison of two sets over which the principal optimizes. By the Wall Lemma, the secure region is contained in the set of payoff vectors that dominate an element of the body. The best equilibrium uses the entire set. The worst equilibrium uses only its part that is connected to the orthant $U_{\max}$ without meeting the body, and that is further reduced by the target payoff. The two sets may differ even under Nondominance (Section \ref{sec:nondominance}), because the body may contain payoff vectors below the wall, which the principal can use as a threat only if she selects the equilibrium. If Nondominance holds and the body coincides with the wall, then the closure of the secure region is the entire set, and, under the hypotheses of Theorem \ref{thm:MDwC monotonic}, the two values coincide: $\overline{V}(p)=V(p)$.

\subsection{Refinements}\label{sec:refinements}

One possible criticism of the approach of this paper is that the worst-case equilibria may be eliminated by refinements, in which case the value of the mechanism design problem is larger than $V(p)$.

Refinements do not affect the lower bound of Proposition \ref{prop:lower}, because the bound holds in every equilibrium of the mechanisms constructed in its proof. They may affect the upper bound of Proposition \ref{prop:upper}, which relies on the three equilibria of the Crossing Lemma. In the crossing equilibrium of alternative \ref{cs:cross}, the offer is accepted and rejected with positive probability, the beliefs after both decisions are derived by Bayes' rule, and refinements that restrict off-path beliefs do not apply. In the equilibria of alternatives \ref{cs:reject} and \ref{cs:accept}, one of the decisions is off the path, and a refinement may eliminate them; in the example of Section \ref{sub:intro example}, the D1 criterion eliminates an equilibrium in which every type accepts.

The proof of the Crossing Lemma is related to the degree theory that underlies strategic stability \citep{kohlbergmertens1986,hillas1990}. I do not know whether the set of equilibria with the agent's payoffs in the closure of the modified region satisfies property (S) of \citet{hillas1990}: every small perturbation of the best-reply correspondence has a fixed point close to the set. If it does, this set contains a stable set of equilibria, and the upper bound of Proposition \ref{prop:upper} holds if the worst case is taken over the stable sets.

\subsection{Irreplicable status quo games}\label{sec:irreplicable}

The benchmark model assumes that the status quo game is replicable. The assumption fails if the status quo game has outcomes that the principal cannot implement herself, for example, if a third party makes payments to the players after a rejection. 

Suppose that the assumption is dropped, so that, possibly, $g(q)\nsubseteq\F(q)$ for some belief $q$. Then the agent's payoff vector $u$ in an equilibrium of the status quo game or the accept--reject game need not be feasible, and the principal's payoff may be higher than $v^{*}(u;q)$. Define the $g$-conditional value:
\begin{multline}\label{eq:conditional g}
v^{g}(u;p)=\sup\Big\{ \alpha v^{R}+(1-\alpha)v^{A}:p=\alpha q^{R}+(1-\alpha)q^{A},\\
(u,v^{R})\in g^{r}(q^{R}),\ (u,v^{A})\in\F^{e}(q^{A})\Big\},
\end{multline}
where the supremum is over $\alpha\in[0,1]$, beliefs $q^{R}$ and $q^{A}$, and $v^{R},v^{A}\in\R$, the constraint on $(q^{R},v^{R})$ is void if $\alpha=0$, the constraint on $(q^{A},v^{A})$ is void if $\alpha=1$, and $\F^{e}$ is the enhancement of the correspondence $q\mapsto\F(q)$. This is the highest payoff of the principal when the agent obtains $u$, the mechanism is rejected with probability $\alpha$, the rejection is followed by an equilibrium of the status quo game, possibly after a cheap-talk message, and the acceptance is followed by an incentive compatible allocation. Then $v^{g}(u;p)\geq v^{*}(u;p)$, with equality if $u$ does not belong to the body, or if the status quo game is replicable. 

The principal's payoff in each of the three equilibria of Section \ref{sub:body} is at most $v^{g}(u;p)$, where $u$ is the agent's payoff vector, and the rest of the proof of Proposition \ref{prop:upper} does not change. Hence the upper bound \eqref{eq:upper bound} holds with $v^{g}$ in place of $v^{*}$. 
The lower bound of Proposition \ref{prop:lower} holds as stated, with $v^{*}$, because, in each equilibrium of the mechanisms constructed in its proof, either every type accepts an incentive compatible allocation, or every type rejects and the principal's payoff is larger than the target payoff. Thus, with an irreplicable status quo game, the two bounds have another source of gap due to the conditional values.

\subsection{Continuation after acceptance}\label{sec:acceptance continuation}

In the model, if the mechanism is accepted, it is implemented and the interaction ends. In some applications, the beliefs matter after an acceptance as well. For example, in bargaining without commitment, as in \citet{skreta_sequentially_2006} and \citet{DovalSkreta22}, some outcomes of the mechanism, such as no trade, are followed by a further interaction between the same parties, with payoffs that depend on the beliefs at that point, and other outcomes, such as trade, are final. The beliefs also matter after the play of the mechanism in mechanism design with aftermarkets \citep{Dworczak20} and in sequential contracting with downstream information disclosure \citep{CalzolariPavan06}.

The offered mechanism together with the continuation game can be treated as a (different) \emph{overall} mechanism. As long as its equilibrium payoff correspondence satisfies the required properties (u.h.c., with nonempty compact convex values), the Crossing Lemma applies. In particular, the upper bound remains valid if the payoffs of the overall mechanism are feasible, or if the sets $\F(q)$ are extended to contain them. Because the implementation in overall mechanisms is more difficult, the lower bound may not be valid anymore. Further discussion of the implementation problem likely depends on the specific application, and is left for future research.

\subsection{Multiple agents}\label{sec:multiple agents}

Many natural applications of mechanism design with a status quo game involve several privately informed agents.\footnote{Examples are cartels and bidding rings \citep{CramtonPalfrey95,TanYilankaya07,HendricksPorterTan08}, mechanisms that can be vetoed by one of several agents \citep{CelikPeters11,BalzerSchneider23}, and bargaining \citep{Kim17}.} An extension of the model to multiple agents requires modelling choices about the timing of the accept--reject decisions (sequential or simultaneous), and about the participants of the status quo game: they may be the same agents, in which case the beliefs revealed by a rejection affect the payoffs of all agents, or other players, as in a competitive market. Such extensions are significantly beyond the scope of this paper and are left for future research. Nevertheless, I expect that the Crossing Lemma remains useful in establishing upper bounds on the principal's payoff.

\renewcommand*{\bibfont}{\footnotesize}
\setlength{\bibitemsep}{0.2\baselineskip}
\setlength{\bibhang}{1.5em}
\begingroup
\singlespacing
\printbibliography
\endgroup
\markboth{MECHANISM DESIGN WITH A STATUS QUO GAME}{MECHANISM DESIGN WITH A STATUS QUO GAME}

\appendix

\section{Preliminaries}\label{app:closure}

The following conventions hold throughout the appendices and the Online Appendix. Let $n=|T|$. Norms are maximum norms: $|u|=\max_{t}|u(t)|$ for $u\in\R^{T}$, and the same norm is used on $\Delta T\subseteq\R^{T}$; $\operatorname{dist}$ is the associated distance between points and sets. For $u,u'\in\R^{T}$, write $\max u=\max_{t}u(t)$, and let $u\vee u'$ be the coordinatewise maximum. Recall that $\kappa>0$ is the bound on the payoffs of the status quo game (Section \ref{sub:Status quo}); such a bound exists because $g$ is u.h.c.\ with compact values, so its graph is compact.

For each belief $q$ and each $(u,v)\in g(q)$, $u\in[-\kappa,\kappa]^{T}$ and $v\in[-\kappa,\kappa]$, and each $(u',v)\in g^{e}(q)$ satisfies $u'\geq-\kappa\mathbb{1}$ and $u'(t)\leq\kappa$ for each $t\in\supp q$. The same holds for each $(u',v)\in g^{r}(q)$, because the posteriors in a split of $q$ have supports in $\supp q$ that together cover $\supp q$. Hence, every element of the body $B_{g}$ is at least $-\kappa\mathbb{1}$ and has a coordinate at most $\kappa$. The cone $(\kappa,\infty)^{T}$ is therefore disjoint from $B_{g}$; it is connected and contains $U_{\max}$, and so it is contained in the secure region $\mathcal{R}$. The correspondence $g^{r}$ has a closed graph, and the body is closed (Lemma \ref{OA-lem:closure} in the Online Appendix). In particular, if $q$ has full support, then $g^{r}(q)$ is closed and bounded, hence compact.

The set $\F$ is closed under the addition of constants. It is also closed under coordinatewise maxima: if $\chi$ and $\chi'$ are incentive compatible allocations with agent payoffs $w$ and $w'$, then the allocation that gives each type $t$ the better of $\chi(t)$ and $\chi'(t)$ is incentive compatible, because a type that reports $s$ receives one of $\chi(s)$ and $\chi'(s)$, and its agent payoffs are $w\vee w'$. Because $\F$ has nonempty interior, there exists a strictly incentive compatible allocation.

\section{Proof of Theorem \ref{thm:virtual}}\label{app:virtual}

Fix a continuous mechanism $m$ and $\epsilon,h,\delta>0$. In this section, distances between beliefs are Euclidean. Let $Q\subseteq\Delta T$ be a finite set such that each belief is within $\delta$ of $Q$, and let $\omega_{m}$ be a modulus of continuity of $m$ on $\Delta T$.

\emph{Allocations.}\quad Let $\chi^{\circ}$ be a strictly incentive compatible allocation (Appendix \ref{app:closure}). Fix a triangulation of $\Delta T$ with mesh at most $h$. For each vertex $q$ of the triangulation, let $\chi_{q}$ be an incentive compatible allocation with payoffs $m(q)$ at the belief $q$. I can choose $\chi_{q}$ such that the payoffs of each player from each $\chi_{q}(s)$ and $\chi^{\circ}(s)$ lie in $[-C,C]$ for some $C<\infty$ that does not depend on $\delta$ and $Q$.
(For example, replace the burned amount of each type by its expectation under $q$. This changes neither the agent's payoffs nor the principal's expected payoff at $q$, and it rules out large burning at types that are unlikely under $q$.) Hence, the principal's payoff from $\chi_{q}$ at a belief $q'$ differs from her payoff in $m(q)$, which is her payoff from $\chi_{q}$ at the belief $q$, by at most $\sum_{s}|q'(s)-q(s)|\,C\leq\sqrt{|T|}\,C|q-q'|$.
For any other belief $q$, let $\chi_{q}$ be the lottery over the allocations at the vertices of a simplex of the triangulation that contains $q$, with the barycentric weights of $q$. The allocation $\chi_{q}$ is incentive compatible, its payoffs at $q$ differ from $m(q)$ by at most $\omega_{m}(h)+\sqrt{|T|}\,Ch$, and its ex post payoffs $u(\chi_{q}(s),t)$ and $v(\chi_{q}(s),s)$ are continuous in $q$, with a modulus of continuity $\omega$ that depends on $h$. 

\emph{Implementing mechanism.}\quad The principal reports a belief $\hat{q}\in Q$, and the agent reports a type $s$ and a belief $q_{A}\in Q$. The allocation is $(1-\epsilon)\chi_{q_{A}}(s)+\epsilon\chi^{\circ}(s)$. In addition, the principal burns $\frac{\epsilon}{2}\big(1-2\hat{q}(s)+|\hat{q}|^{2}\big)\in[0,\epsilon]$, and the agent burns a fine larger than $2C$ if $|q_{A}-\hat{q}|>2\delta$.

\emph{Equilibria.}\quad The fine does not depend on $s$, and the principal's burned amount does not affect the agent, so the report $s=t$ is strictly dominant for each type $t$. At the belief $q$, the principal's expected burned amount is $\frac{\epsilon}{2}\big(1-|q|^{2}+|\hat{q}-q|^{2}\big)$, a quadratic scoring rule, and her report affects nothing else. Hence, each of her reports is a point of $Q$ closest to $q$, and any two of them are within $2\delta$ of each other. A report $q_{A}$ further than $2\delta$ from each of her reports leads to the fine with probability $1$, which exceeds any gain from the allocation, whereas one of her reports avoids the fine. Hence, each report $q_{A}$ of the agent is within $3\delta$ of $q$, and his expected fine is at most $2\omega(3\delta)$, the largest gain from $q_{A}$ over one of her reports.

It follows that in each equilibrium at each belief $q$, the ex post payoffs from the allocation $\chi_{q_{A}}(s)$ differ from those of $\chi_{q}(s)$ by at most $\omega(3\delta)$ for each type, and the payoffs differ from $m(q)$ by at most $2C\epsilon+\epsilon+3\omega(3\delta)+\omega_{m}(h)+\sqrt{|T|}\,Ch$. If $h$ is small, and then $\delta$ is small, this is at most $(2C+2)\epsilon$, which does not depend on $q$. The same bound holds for the convex hull of the equilibrium payoffs, and the implementing mechanism is finite, so equilibria exist. Hence, $m$ is virtually implementable.

\section{Proof of the Wall Lemma}\label{app:wall}

The main step of the proof is a separation property: every continuous path of agent payoff vectors that starts below all payoffs of the status quo game and ends above all of them meets the body.

\begin{lem}\label{lem:separation}
Let $\gamma:[0,1]\to\R^{T}$ be a continuous path with $\gamma(0)<-\kappa\mathbb{1}$ and $\gamma(1)>\kappa\mathbb{1}$. Then $\gamma(s)\in B_{g}$ for some $s\in[0,1]$.
\end{lem}

The proof uses Kakutani's fixed point theorem. The types choose between the payoffs $\gamma(s)$ and the status quo game, and a fictitious player chooses the position $s$ on the path: she moves to the end of the path if some type strictly prefers the status quo game, and to the beginning if every type strictly prefers $\gamma(s)$.

\begin{proof}
For $s\in[0,1]$ and $c\in[-\kappa,\kappa]^{T}$, let $\mu(s,c)=\max_{t}\big(c(t)-\gamma(s)(t)\big)$ be the largest gain of a type from the status quo payoffs $c$ over the payoffs $\gamma(s)$, and let $T(s,c)\subseteq T$ be the set of types that attain the maximum. Let $K=[0,1]\times\Delta T\times[-\kappa,\kappa]^{T}$ and, for $x=(s,q,c)\in K$, let
\[\Phi(x)=S(\mu(s,c))\times\Delta(T(s,c))\times g_{a}(q),\]
where $S(\mu)=\{1\}$ if $\mu>0$, $S(\mu)=\{0\}$ if $\mu<0$, and $S(0)=[0,1]$, and $\Delta(T')$ is the set of beliefs with support in $T'$. The correspondence $\Phi:K\rightrightarrows K$ is u.h.c.\ with nonempty convex compact values: $\mu$ is continuous, $T(s',c')\subseteq T(s,c)$ for $(s',c')$ close to $(s,c)$, and $g_{a}$ is u.h.c.\ with nonempty convex compact values in $[-\kappa,\kappa]^{T}$ by the assumptions on the status quo game (Section \ref{sub:Status quo}). By Kakutani's theorem, there is $x=(s,q,c)$ with $x\in\Phi(x)$.

At the fixed point, $\mu(s,c)=0$. Indeed, if $\mu(s,c)>0$, then $s=1$, and $\mu(1,c)<0$, because $c\leq\kappa\mathbb{1}<\gamma(1)$. If $\mu(s,c)<0$, then $s=0$, and $\mu(0,c)>0$, because $c\geq-\kappa\mathbb{1}>\gamma(0)$. Hence, $\gamma(s)\geq c$, with equality for each type in $T(s,c)$, which contains $\supp q$. Because $c\in g_{a}(q)$, the payoff vector $\gamma(s)$ belongs to $g^{e}_{a}(q)\subseteq B_{g}$.
\end{proof}

\begin{proof}[Proof of the Wall Lemma]
Suppose, by contradiction, that there is $u\in\mathcal{R}$ such that no $w\in B_{g}$ satisfies $w\leq u$; that is, the lower orthant $u-\R^{T}_{+}$ is disjoint from $B_{g}$. Pick $\eta>0$ large enough that $u-\eta\mathbb{1}<-\kappa\mathbb{1}$, and pick $z\in U_{\max}$, so that $z>\kappa\mathbb{1}$. Since $\mathcal{R}$ is an open connected subset of a Euclidean space, it is path-connected, and there is a continuous path from $u$ to $z$ that stays in $\mathcal{R}$. Concatenating it with the segment from $u-\eta\mathbb{1}$ to $u$, which lies in $u-\R^{T}_{+}$, yields a continuous path $\gamma$ with $\gamma(0)<-\kappa\mathbb{1}$ and $\gamma(1)>\kappa\mathbb{1}$ that avoids $B_{g}$: the first leg lies in $u-\R^{T}_{+}$, which is disjoint from $B_{g}$ by assumption, and the second leg lies in $\mathcal{R}$, which is disjoint from $B_{g}$ by definition --- a contradiction with Lemma \ref{lem:separation}. Hence $w'\leq u$ for some $w'\in B_{g}$. The segment from $u\in\mathcal{R}$ to $w'\notin\mathcal{R}$ contains a point $w\in W_{g}$, and $w\leq u$.
\end{proof}

\section{Crossing Lemma}\label{app:crossing}

In this Appendix, I prove the Crossing Lemma of Section \ref{sub:crossing}. The proof has three parts. Section \ref{app:crossing smooth} states and proves a version of the Lemma for a smooth model. Section \ref{app:crossing reduction} approximates a labelled wall and a mechanism with smooth models. Section \ref{app:crossing conclusion} concludes with the limit argument.

If there is only one type, the Lemma holds directly. In the rest of the proof, $n\geq2$.

\subsection{Preliminaries}\label{app:crossing statement}

Throughout this section, all sets are subsets of $\R^{T}$ unless stated otherwise, and \emph{smooth} means infinitely differentiable. A smooth map $h:A\to\R^{T}$ from a manifold $A$, possibly with boundary, is \emph{transversal} to a smooth map $m:B\to\R^{T}$ from a manifold $B$ without boundary if $dh(T_{a}A)+dm(T_{b}B)=\R^{T}$ whenever $h(a)=m(b)$, for $h$ and for its restriction to $\partial A$; the solutions $(a,b)$ of $h(a)=m(b)$ then form a manifold of dimension $\dim A+\dim B-n$ whose boundary consists of the solutions with $a\in\partial A$. Transversality of a map to a submanifold is defined as usual. The tools from differential topology are Sard's theorem and the degree modulo two \citep[\S 2 and \S 4]{milnor1965}, and the preimage theorem for manifolds with boundary and parametric transversality \citep[Chapter 2, \S 1 and \S 3]{gp1974}. A \emph{mollification} of a continuous function $f$ on $\R^{T}$ is its convolution $f_{\eta}(x)=\int f(x-y)\phi_{\eta}(y)dy$ with a smooth probability density $\phi_{\eta}$ that vanishes outside the ball of radius $\eta>0$. The function $f_{\eta}$ is smooth, its value at $x$ is an average of the values of $f$ within $\eta$ of $x$, and $f_{\eta}\to f$ uniformly on compact sets as $\eta\to0$; if $f$ is $1$-Lipschitz, then $|f_{\eta}-f|\leq\eta$.

The Lemma and the definition of a labelled wall $(U,L)$ with the wall $W=\partial U$ and properties (W) and (L) are stated in Section \ref{sub:crossing}. Property (L) implies that every $u\in W$ has a coordinate $u(t)\leq\kappa$, because a label of $u$ has a type in its support.

For a mechanism $m\in\M$, let $B_m=\bigcup_q m^{e}_{a}(q)$ and $L_m(u)=\{q:u\in m^{e}_{a}(q)\}$. For $m\in\M$, the correspondence $m_{a}$ is u.h.c.\ with nonempty convex compact values, and $m^{e}_{a}$ is its enhancement. Throughout the proof of the Lemma, I assume without loss of generality that $\kappa$ is so large that the values of $m_{a}$, which are bounded, lie in $[-\kappa,\kappa]^{T}$. In this notation, alternative \ref{cs:reject} of the Lemma says that there are $u\in W$ with $p\in L(u)$ and $w\in B_m$ with $w\leq u$, alternative \ref{cs:accept} says that $m^{e}_{a}(p)\cap\operatorname{cl}U\neq\emptyset$, and alternative \ref{cs:cross} says that there are $u\in W\cap B_m$, $q^A\in L_m(u)$, and $q^R\in L(u)$ such that $p\in[q^A,q^R]$.

In Section \ref{app:crossing smooth}, the symbols $U$, $W$, $\ell$, and $m$ refer to a smooth model, defined below. In Sections \ref{app:crossing reduction} and \ref{app:crossing conclusion}, $(U,L)$ is the labelled wall and $m$ is the mechanism of the Crossing Lemma, and the smooth models are those of Lemma \ref{lem:approximation}, indexed by $\epsilon$.

\subsection{Smooth models}\label{app:crossing smooth}

The smooth version of the Lemma replaces the labelled wall and the mechanism by the following data.

\begin{defn}[Smooth model]\label{def:smooth model}
Let $K>0$. A \emph{smooth model} with bound $K$ is a triple $(U,\ell,m)$ such that
\begin{enumerate}[label=(\protect\propname)]
  \renewcommand{\theenumi}{(\propname)}
\item\label{sm:wall} $U\subseteq\R^{T}$ is open, $\operatorname{cl}U$ is a smooth manifold with boundary $W=\partial U$, $(K,\infty)^{T}\subseteq U$, and every $u\in W$ satisfies $u\geq-K\mathbb{1}$ and $\min_{t}u(t)\leq K$;
\item\label{sm:labels} $\ell:W\to\operatorname{int}\Delta T$ is smooth, and for each $\eta>0$ there is $H$ such that $\ell_{t}(u)<\eta$ whenever $u\in W$ and $u(t)>H$;
\item\label{sm:mechanism} $m:\operatorname{int}\Delta T\to\R^{T}$ is smooth, $m\geq-K\mathbb{1}$, for each $k\in\R$ the set $\{q:\min_{t}m_{t}(q)\leq k\}$ is a compact subset of $\operatorname{int}\Delta T$, with $Q=\{q:\min_{t}m_{t}(q)\leq K\}$ denoting this set for $k=K$, and the maps $m$ and $(q,\tau)\mapsto m(q)+\tau\mathbb{1}$, the latter on $\operatorname{int}\Delta T\times(0,\infty)$, are transversal to $W$.
\end{enumerate}
\end{defn}

Property \ref{sm:wall} of a smooth model is the smooth counterpart of property (W) of a labelled wall, together with the consequence of property (L) that every wall point has a coordinate at most $\kappa$. Property \ref{sm:labels} replaces the support cap of a labelled wall by a label cap: the label of a wall point puts a small weight on a type whose payoff is high. Property \ref{sm:mechanism} is the counterpart of the enhancement. The enhancement allows the payoffs of the types outside the support of a belief to be arbitrarily high; the approximation in Section \ref{app:crossing reduction} lifts all coordinates of the mechanism payoff as the belief approaches the boundary of the simplex, so that the payoff enters the cone $(K,\infty)^{T}$. The transversality in property \ref{sm:mechanism} is a position requirement, which a generic translation of $m$ satisfies.

\begin{lem}\label{lem:smooth crossing}
Let $(U,\ell,m)$ be a smooth model and let $p\in\operatorname{int}\Delta T$. Suppose that
\begin{enumerate}[label=(\roman*)]
\item\label{sc:reject} no $w\in m(\operatorname{int}\Delta T)$ satisfies $w\leq u$ for a $u\in W$ with $\ell(u)=p$, and
\item\label{sc:accept} $m(p)\notin\operatorname{cl}U$.
\end{enumerate}
Then there are $q\in\operatorname{int}\Delta T$ with $m(q)\in W$ and $s\in(0,1)$ such that $p=(1-s)q+s\ell(m(q))$.
\end{lem}

Hypothesis \ref{sc:reject} is the failure of \ref{cs:reject}, and hypothesis \ref{sc:accept} is the failure of \ref{cs:accept}. The conclusion is \ref{cs:cross}, with $q^{A}=q$, $q^{R}=\ell(m(q))$, and the payoff vector $u=m(q)$, which is the mechanism payoff at $q^{A}$ and a wall point labelled $q^{R}$.

\begin{proof}
Let $P=m^{-1}(W)$ be the set of \emph{switching beliefs}, the beliefs at which the mechanism payoff lies on the wall, and call a point $u\in W$ with $\ell(u)=\zeta$ a \emph{contact} at $\zeta$. The map $m$ is proper, because $\{q:|m(q)|\leq k\}$ lies in the compact set $\{q:\min_{t}m_{t}(q)\leq k\}$ of property \ref{sm:mechanism}; hence $m(\operatorname{int}\Delta T)$ is closed. Note that $q\in Q$ whenever $m(q)\notin U$, because $(K,\infty)^{T}\subseteq U$.

\emph{Step 1: Hypotheses near $p$.}\quad Hypotheses \ref{sc:reject} and \ref{sc:accept} hold on a neighborhood of $p$: there is a compact neighborhood $\mathcal{N}\subseteq\operatorname{int}\Delta T$ of $p$ such that no mechanism payoff lies below a contact at any $\zeta\in \mathcal{N}$, and $m(\mathcal{N})\cap\operatorname{cl}U=\emptyset$. The second claim holds because $m$ is continuous and $\operatorname{cl}U$ is closed. For the first, the set of pairs $(u,w)\in W\times m(\operatorname{int}\Delta T)$ with $\ell(u)\in \mathcal{N}$ and $w\leq u$ is compact, by the label cap \ref{sm:labels}, the closedness of $m(\operatorname{int}\Delta T)$, and $-K\mathbb{1}\leq w\leq u$; its image under $(u,w)\mapsto\ell(u)$ is a compact set of beliefs that does not contain $p$, by \ref{sc:reject}, so a smaller $\mathcal{N}$ avoids it.

\emph{Step 2: Three manifolds with boundary $P$.}\quad For a switching belief $q$, the payoff vector $m(q)$ lies on the wall, and $\ell(m(q))$ is the belief after rejection associated with this wall point. The Lemma asserts that $p$ lies on the segment from $q$ to $\ell(m(q))$ for some switching belief $q$. The set $P$ is closed and contained in $Q$, hence compact, and it is a smooth $(n-2)$-manifold without boundary, because $m$ is transversal to $W$. It is the common boundary of three compact $(n-1)$-manifolds.

(Sweep) The \emph{sweep}
\[\Psi:P\times[0,1]\to\Delta T,\qquad\Psi(q,s)=(1-s)q+s\ell(m(q)),\]
traces the segments from the switching beliefs to their rejection beliefs; the Lemma asserts that $\Psi(q,s)=p$ has a solution with $s\in(0,1)$. Figure \ref{fig:sweep} shows the three-type case: $P$ and $\ell(m(P))$ are closed curves in the simplex, and the crossing is the segment through $p$ from the switching belief $q^{A}$ to its rejection belief $q^{R}=\ell(m(q^{A}))$. The figure draws the domain $P\times[0,1]$ above the simplex, with $(q,s)$ at height $s$ over $\Psi(q,s)$, so that $P\times\{1\}$ lies over $\ell(m(P))$ and $(q^{A},s)$ lies over $p$. The domain is a compact manifold with boundary $P\times\{0,1\}$.

(Outside beliefs) Let $N_{0}=\{q\in\operatorname{int}\Delta T:m(q)\notin U\}$ be the set of beliefs at which the mechanism payoff lies outside the region. Since $\operatorname{cl}U$ is a manifold with boundary $W$, so is $\R^{T}\setminus U$, and since $m$ is transversal to $W$, $N_{0}$ is a manifold with boundary $P$. It is compact, because $N_{0}\subseteq Q$, and $\mathcal{N}$ lies in its interior by Step 1. Let $\iota:N_{0}\to\Delta T$ be the inclusion.

(Depths) Let $N_{1}=\{(q,\tau)\in\operatorname{int}\Delta T\times[0,\infty):m(q)+\tau\mathbb{1}\in W\}$ be the set of pairs of a belief and a depth $\tau$ such that the wall point $m(q)+\tau\mathbb{1}$ lies at distance $\tau$ along the diagonal above the mechanism payoff $m(q)$. By the transversality in property \ref{sm:mechanism}, $N_{1}$ is a manifold with boundary $P\times\{0\}$. It is compact: if $m(q)+\tau\mathbb{1}\in W$, then $\min_{t}(m_{t}(q)+\tau)\leq K$, so $q\in Q$ and $\tau\leq K-\min_{t}m_{t}(q)\leq2K$. Let $\Phi_{1}(q,\tau)=\ell(m(q)+\tau\mathbb{1})$, a smooth map into $\operatorname{int}\Delta T$ that coincides with $\ell\circ m$ on the boundary. Its image is the set of labels of the wall points that have a mechanism payoff below them along the diagonal.

\emph{Step 3: Closed manifold and degree.}\quad Glue $N_{0}$ to $P\times[0,1]$ along $P=P\times\{0\}$, and $N_{1}$ along $P=P\times\{1\}$. The result $\mathcal{X}$ is a compact manifold without boundary. Let $\Phi:\mathcal{X}\to\Delta T$ be equal to $\iota$ on $N_{0}$, to $\Psi$ on $P\times[0,1]$, and to $\Phi_{1}$ on $N_{1}$; the three maps agree on the seams, so $\Phi$ is continuous, and it is smooth off the seams. In Figure \ref{fig:sweep}, $N_{0}$ is the flat region of the simplex bounded by $P$, the band rises from $P$ to $P\times\{1\}$, and $N_{1}$ is a cap attached along $P\times\{1\}$ and drawn over its image under $\Phi_{1}$, with a fold where several depths lie over one belief. In this drawing, $\Phi$ is the vertical projection onto the simplex.\footnote{The manifold $\mathcal{X}$ has corners along the two seams, and $\Phi$ is only continuous there. The smooth structure extends across the seams \citep[Chapter 8, \S 2]{hirsch1976}, and the degree modulo two of a continuous map from a closed manifold to a connected manifold of the same dimension is defined by smooth approximation and equals the number of preimages modulo two at a regular value near whose preimages the map is smooth \citep[Chapter 5, \S 1]{hirsch1976}. Alternatively, the proof in \citet[\S 4]{milnor1965} applies directly: the preimage of a generic segment between two targets is a compact one-manifold, pieced together from arcs in the three manifolds that meet at the seams, and it has an even number of boundary points.} Call a target $\zeta\in\operatorname{int}\Delta T$ \emph{generic} if it is a regular value of $\Psi$ on $P\times(0,1)$ and of $\Phi_{1}$ on the interior of $N_{1}$, and lies outside $P\cup\ell(m(P))$, the image of the seams. Generic targets have full measure, by Sard's theorem and because $P\cup\ell(m(P))$ is the image of an $(n-2)$-manifold. For a generic $\zeta$, the preimage $\Phi^{-1}(\zeta)$ is finite and
\begin{equation}\label{eq:glued count}
\#\Phi^{-1}(\zeta)=\mathbf{1}[m(\zeta)\notin U]+\#\Psi^{-1}(\zeta)+\#\Phi_{1}^{-1}(\zeta).
\end{equation}
By the theorem on the degree modulo two \citep[\S 4]{milnor1965}, the parity of \eqref{eq:glued count} is the same for every generic target.

\emph{Step 4: Evaluation.}\quad (Near $p$) Let $\zeta\in \mathcal{N}$ be generic. By Step 1, $m(\zeta)\notin\operatorname{cl}U$, so the first term of \eqref{eq:glued count} is $1$. If $\Phi_{1}(q,\tau)=\zeta$, then $u=m(q)+\tau\mathbb{1}$ is a contact at $\zeta$ and the mechanism payoff $m(q)\leq u$ lies below it, which Step 1 excludes; so the third term is $0$. Hence $\#\Psi^{-1}(\zeta)+1$ has the common parity. In Figure \ref{fig:sweep}, the points of $\mathcal{X}$ over $p$ are $p$ itself in $N_{0}$ and $(q^{A},s)$ in the band.

(Deep target) Fix $t$. Let $C$ be such that $|m(q)|\leq C$ on the compact set $Q$, and let $\eta>0$ be smaller than every coordinate of every point of three compact subsets of $\operatorname{int}\Delta T$: the set $Q$, the image of $\Psi$, which is compact and lies in $\operatorname{int}\Delta T$ because $P$ and $\ell(m(P))$ do, and the image under $\ell$ of $\{u\in W:\max u\leq C+2K\}$. Let $y^{*}$ be a generic target with $y^{*}(t)<\eta$. The first term of \eqref{eq:glued count} is $0$, because $y^{*}\notin Q$, so $m(y^{*})\in(K,\infty)^{T}\subseteq U$. The second term is $0$, because $y^{*}$ is not in the image of $\Psi$. The third term is $0$: if $\Phi_{1}(q,\tau)=y^{*}$, then $u=m(q)+\tau\mathbb{1}\in W$ has $\ell_{t}(u)<\eta$, so $\max u>C+2K$; since $\tau\leq2K$, $\max_{t'}m_{t'}(q)=\max u-\tau>C$, so $q\notin Q$ and $\min_{t'}m_{t'}(q)>K$; then $\min_{t'}u(t')>K$, which contradicts property \ref{sm:wall}. Hence the common parity is $0$, and $\#\Psi^{-1}(\zeta)$ is odd for every generic $\zeta\in \mathcal{N}$.

(Conclusion) In particular, $\Psi(q,s)=\zeta$ has a solution for every generic $\zeta\in \mathcal{N}$. Take generic $\zeta_{j}\to p$ and solutions $(q_{j},s_{j})$. Since $P\times[0,1]$ is compact, along a subsequence $(q_{j},s_{j})\to(q,s)$, and $\Psi(q,s)=p$ by continuity. If $s=0$, then $m(p)=m(q)\in W\subseteq\operatorname{cl}U$, which contradicts \ref{sc:accept}. If $s=1$, then $u=m(q)$ is a contact at $p$ and a mechanism payoff, and $u\leq u$ contradicts \ref{sc:reject}. Hence $s\in(0,1)$.
\end{proof}

\subsection{Approximation}\label{app:crossing reduction}

Let $(U,L)$, $m$, and $p$ be as in the Crossing Lemma. I approximate the labelled wall and the mechanism by smooth models. The following lemma collects the properties of the approximation that the limit argument of Section \ref{app:crossing conclusion} uses.

\begin{lem}\label{lem:approximation}
For every $\epsilon\in(0,1/n]$ there is a smooth model $(U_\epsilon,\ell_\epsilon,m_\epsilon)$ with bound $\kappa+1$ and wall $W_\epsilon=\partial U_\epsilon$ such that
\begin{enumerate}[label=(\alph*)]
\item\label{ap:wall} $U_\epsilon\subseteq U$, and every point of $W_\epsilon$ lies within $\epsilon$ of $W$;
\item\label{ap:labels} for every $u\in W_\epsilon$, the label $\ell_\epsilon(u)$ lies within $\epsilon$ of $\operatorname{conv}\bigcup\{L(w):w\in W,\ |w-u|\leq\epsilon\}$;
\item\label{ap:mechanism} $m_\epsilon=f_\epsilon+e_\epsilon$, where, for each $q\in\operatorname{int}\Delta T$, the point $f_\epsilon(q)$ lies within $\epsilon$ of $m_{a}(q')$ for some $q'\in\Delta T$ with $|q'-q|<\epsilon$, and $e_\epsilon(q)\geq0$ is concentrated on the types with probability below $\epsilon$, in the sense that $e_{\epsilon,t}(q)\leq\epsilon\max_{t'} e_{\epsilon,t'}(q)$ whenever $q(t)\geq\epsilon$.
\end{enumerate}
\end{lem}

\begin{proof}
Fix $\epsilon$ and let $\delta=\epsilon/(16n)$. By Cellina's theorem \citep{cellina1969} and a mollification, for a u.h.c.\ correspondence with nonempty convex compact values, there is a smooth function whose graph lies within $\delta$ of the graph of the correspondence, and whose values lie in the convex hull of its values.

\emph{Wall.}\quad Let $d=\operatorname{dist}(\cdot,W)$, let $d_{\delta}$ be a mollification of $d$, so that $|d_{\delta}-d|\leq\delta$, and let $\lambda\in(\delta,2\delta)$ be a regular value of $d_{\delta}$ (Sard's theorem). Let $U_\epsilon$ be the component of $\{d_{\delta}>\lambda\}$ that contains the cone $(\kappa+1,\infty)^{T}$; on the cone, $d\geq1$, because every point of $W$ has a coordinate at most $\kappa$. The set $U_\epsilon$ is connected, meets $U$, and is disjoint from $W$, where $d_{\delta}\leq\delta<\lambda$; hence $U_\epsilon\subseteq U$. Its closure is a smooth manifold with boundary $W_\epsilon\subseteq\{d_{\delta}=\lambda\}$, and every point of $W_\epsilon$ lies within $3\delta$ of $W$. This gives \ref{ap:wall} and, because $u\geq-\kappa\mathbb{1}$ for each $u\in W$, property \ref{sm:wall} of a smooth model with bound $\kappa+1$.

\emph{Labels.}\quad For $u\in\R^{T}$, let $\tilde L(u)$ be the convex hull of the labels $L(w)$ of the wall points $w\in W$ with $|w-u|\leq2d(u)$. The correspondence $\tilde L$ is u.h.c.\ with nonempty convex compact values, because $L$ has closed graph. Let $\ell_0:\R^{T}\to\Delta T$ be the smooth function of Cellina's theorem: for each $u$, there is $u'$ with $|u'-u|<\delta$ and $\operatorname{dist}(\ell_0(u),\tilde L(u'))<\delta$. Fix a smooth nonincreasing $\beta:\R\to(0,1]$ with $\beta=1$ on $(-\infty,\kappa+3]$ and $\beta(x)\to0$ as $x\to\infty$, and for $u\in W_\epsilon$, let
\[\ell_{\epsilon,t}(u)=\frac{\beta(u(t))(\ell_{0,t}(u)+\delta)}{\sum_s\beta(u(s))(\ell_{0,s}(u)+\delta)}.\]
Every $u\in W_\epsilon$ has a coordinate $u(s)\leq\kappa+1$, so the denominator is at least $\delta$, and $\ell_{\epsilon,t}(u)\leq\beta(u(t))(1+\delta)/\delta$; this is the label cap in property \ref{sm:labels} of a smooth model. For \ref{ap:labels}, let $u\in W_\epsilon$ and let $u'$ be as above, so that $d(u')<4\delta$. If $u(t)>\kappa+3$, then each wall point $w$ within $2d(u')$ of $u'$ has $w(t)>\kappa$, and its labels assign probability zero to $t$ by property \ref{w:labels} of the labelled wall; hence $\ell_{0,t}(u)<\delta$. So, the weights $\beta(u(s))$ differ from $1$ only at coordinates with $\ell_{0,s}(u)<\delta$, and a direct computation gives $|\ell_\epsilon(u)-\ell_0(u)|\leq5n\delta$. Thus, $\ell_\epsilon(u)$ lies within $5n\delta+\delta\leq\epsilon$ of $\tilde L(u')$, which is the convex hull of the labels of wall points within $8\delta$ of $u'$, hence within $9\delta\leq\epsilon$ of $u$.

\emph{Mechanism.}\quad Let $f:\Delta T\to[-\kappa,\kappa]^{T}$ be the smooth function of Cellina's theorem for $m_{a}$: for each $q$, there is $q'$ with $|q'-q|<\delta$ and $\operatorname{dist}(f(q),m_{a}(q'))<\delta$. Fix a smooth $h:(0,\infty)\to\R_{+}$ with $h=0$ on $[\epsilon,\infty)$ and $h(x)\to\infty$ as $x\to0$, let $\chi_t(q)=h(q(t))$ and $|\chi|_1=\sum_t\chi_t$, and for $q\in\operatorname{int}\Delta T$, let
\[e_\epsilon(q)=\chi(q)+\epsilon^{2}|\chi(q)|_{1}\mathbb{1},\qquad f_\epsilon(q)=f(q)+c,\qquad m_\epsilon(q)=f_\epsilon(q)+e_\epsilon(q),\]
where $c\in\R^{T}$ is a constant with $|c|<\delta$. The lift $e_\epsilon$ sends the payoffs at beliefs near the faces of the simplex into the cone, as the enhancement does. Then, $m_\epsilon\geq-(\kappa+1)\mathbb{1}$ and $\min_tm_{\epsilon,t}(q)\geq-\kappa-1+\epsilon^{2}|\chi(q)|_1$, so each set $\{q:\min_tm_{\epsilon,t}(q)\leq k\}$ is a compact subset of $\operatorname{int}\Delta T$. By parametric transversality, for almost every $c$, the maps $m_\epsilon$ and $(q,\tau)\mapsto m_\epsilon(q)+\tau\mathbb{1}$ are transversal to $W_\epsilon$; fix such $c$. This is property \ref{sm:mechanism} of a smooth model with bound $\kappa+1$. For \ref{ap:mechanism}, $f_\epsilon(q)$ lies within $2\delta\leq\epsilon$ of $m_{a}(q')$, $e_\epsilon\geq0$, and if $q(t)\geq\epsilon$, then $\chi_t(q)=0$ and $e_{\epsilon,t}(q)=\epsilon^{2}|\chi(q)|_1\leq n\epsilon^{2}\max_{t'}\chi_{t'}(q)\leq\epsilon\max_{t'}e_{\epsilon,t'}(q)$, as $n\epsilon\leq1$.
\end{proof}

\subsection{Conclusion}\label{app:crossing conclusion}

Let $\epsilon_j\to0$, and let $(U_j,\ell_j,m_j)$, with walls $W_j$ and $m_j=f_j+e_j$, be the smooth models of Lemma \ref{lem:approximation} for $\epsilon=\epsilon_j$. All limits below are taken along a subsequence.

\emph{Step 1: Limits of mechanism payoffs.}\quad Let $q_j\in\operatorname{int}\Delta T$. By property \ref{ap:mechanism}, $f_j(q_j)$ lies within $\epsilon_j$ of $m_{a}(q'_j)\subseteq[-\kappa,\kappa]^{T}$ for some $q'_j$ with $|q'_j-q_j|<\epsilon_j$, so $f_j(q_j)$ is bounded. If $m_j(q_j)$ is bounded and $q_j\to q^A$, then every limit point of $m_j(q_j)$ lies in $m^{e}_{a}(q^A)$. Indeed, let $m_j(q_j)\to w$, $f_j(q_j)\to f$, and $e_j(q_j)\to e\geq0$. Then, $q'_j\to q^A$, and $f\in m_{a}(q^A)$, because $m_{a}$ has closed graph. If $q^A(t)>0$, then $q_j(t)\geq\epsilon_j$ for large $j$, so $e_{j,t}(q_j)\leq\epsilon_j\max_s e_{j,s}(q_j)\to0$. Thus, $w=f+e$, where $e\geq0$ vanishes on $\supp q^A$. If $m_j(q_j)$ is unbounded, then there is a type $t$ such that $m_{j,t}(q_j)\to\infty$ and $q_j(t)\to0$. Indeed, $\max_s e_{j,s}(q_j)\to\infty$, with the maximum attained at a fixed type $t$. If $q_j(t)\geq\epsilon_j$, then property \ref{ap:mechanism} gives $e_{j,t}(q_j)\leq\epsilon_je_{j,t}(q_j)$, which is impossible for large $j$; so $q_j(t)<\epsilon_j$.

\emph{Step 2: Limits of wall points.}\quad Let $u_j\in W_j$. Each $u_j\geq-(\kappa+1)\mathbb{1}$, by property \ref{sm:wall} of a smooth model. If $u_j(t)\to\infty$, then $\ell_{j,t}(u_j)\to0$. Indeed, for large $j$, every wall point $w\in W$ within $\epsilon_j$ of $u_j$ has $w(t)>\kappa$, so its labels assign probability zero to $t$ by property \ref{w:labels} of the labelled wall, and $\ell_{j,t}(u_j)\leq\epsilon_j$ by property \ref{ap:labels}. If $u_j\to u$ and $\ell_j(u_j)\to q^R$, then $u\in W$ and $q^R\in L(u)$. Indeed, $u\in W$ by property \ref{ap:wall}. By property \ref{ap:labels} and Carath\'eodory's theorem, $\ell_j(u_j)$ lies within $\epsilon_j$ of a convex combination of $n$ labels $p^i_j\in L(w^i_j)$ of wall points $w^i_j$ with $|w^i_j-u_j|\leq\epsilon_j$. In the limit, $w^i_j\to u$ and $p^i_j\to p^i\in L(u)$, by the closed graph of $L$, and $q^R$ is a convex combination of the labels $p^i$. Hence, $q^R\in L(u)$, because $L(u)$ is convex.

\emph{Step 3: Three cases.}\quad For each $j$, either hypothesis \ref{sc:accept} of Lemma \ref{lem:smooth crossing} fails for the model $(U_j,\ell_j,m_j)$ at $p$, or hypothesis \ref{sc:reject} fails, or the Lemma applies. One of the three cases holds for infinitely many $j$, and I restrict attention to these $j$. Each case leads to the corresponding alternative of the Crossing Lemma.

(Accept) Suppose that $m_j(p)\in\operatorname{cl}U_j\subseteq\operatorname{cl}U$ for each $j$. Once $\epsilon_j<\min_tp(t)$, property \ref{ap:mechanism} gives $e_j(p)=0$, so $m_j(p)=f_j(p)$ is bounded. By Step 1, a limit point of $m_j(p)$ lies in $m^{e}_{a}(p)\cap\operatorname{cl}U$. This is \ref{cs:accept}.

(Reject) Suppose that, for each $j$, there are a contact $u_j\in W_j$ at $p$ and a mechanism payoff $w_j=m_j(q_j)\leq u_j$. Because $\ell_j(u_j)=p$ has full support, $(u_j)$ is bounded by Step 2, and so is $(w_j)$, as $w_j\geq-(\kappa+1)\mathbb{1}$. Let $u_j\to u$, $w_j\to w$, and $q_j\to q^A$. Then, $w\leq u$; by Step 2, $u\in W$ and $p\in L(u)$; and by Step 1, $w\in m^{e}_{a}(q^A)\subseteq B_m$. This is \ref{cs:reject}.

(Cross) Suppose that, for each $j$, there are a switching belief $q_j$ and $s_j\in(0,1)$ with $u_j=m_j(q_j)\in W_j$ and $p=(1-s_j)q_j+s_j\ell_j(u_j)$. If $(u_j)$ is unbounded, then, by Steps 1 and 2, there is a type $t$ such that $q_j(t)\to0$ and $\ell_{j,t}(u_j)\to0$, which contradicts $p(t)>0$. Hence, $(u_j)$ is bounded. Let $u_j\to u$, $q_j\to q^A$, $\ell_j(u_j)\to q^R$, and $s_j\to s$. By Steps 1 and 2, $u\in W\cap m^{e}_{a}(q^A)$, that is, $u\in W\cap B_m$ with $q^A\in L_m(u)$, and $q^R\in L(u)$; and $p=(1-s)q^A+sq^R\in[q^A,q^R]$. This is \ref{cs:cross}, which completes the proof of the Crossing Lemma.

\section{Proofs of Propositions \ref{prop:upper} and \ref{prop:lower}}\label{app:MDwC regular}

This appendix proves the upper bound of Proposition \ref{prop:upper} and the lower bound of Proposition \ref{prop:lower}. The first subsection proves the upper bound, using the Crossing Lemma (Section \ref{sub:crossing}). I add to the wall of the secure region the payoff vectors whose feasible minorants all lie in $D(p,\bar{v})$, so that the modified region becomes the region of a labelled wall, and I apply the Crossing Lemma to this wall. The second subsection proves the lower bound. For a payoff vector $u$ in the attainable region, I construct a continuous mechanism whose payoffs move along a thin tube around a path in the attainable region, from $u$ at the prior to a point above $u_{\max}$ at the beliefs without full support; the mechanism has the properties (i)--(iii) of Section \ref{sec:lower bound}.

Throughout this appendix, $p$ has full support. Recall that every element of the body $B_{g}$ has a coordinate at most $\kappa$ (Appendix \ref{app:closure}).

\subsection{Upper bound}

Fix $\bar{v}<V(p)$ and a mechanism $m\in\M$ such that the principal's payoff is larger than $\bar{v}$ in every equilibrium of $C(m,g)(p)$; such a mechanism exists by the definition of $V(p)$. I show that $C(m,g)(p)$ has an equilibrium in which the agent's payoff vector $u$ belongs to $\operatorname{cl}\mathcal{R}(p,\bar{v})$. The principal's payoff in this equilibrium is larger than $\bar{v}$, and it is at most $v^{*}(u;p)$, because every equilibrium payoff vector of the accept--reject game belongs to $\F(p)$. Hence, $\sup_{u\in\operatorname{cl}\mathcal{R}(p,\bar{v})}v^{*}(u;p)>\bar{v}$, and the minimum in \eqref{eq:upper bound} is equal to $\bar{v}$. Because $\bar{v}<V(p)$ is arbitrary, the right-hand side of \eqref{eq:upper bound} is at least $V(p)$.

\emph{Equilibria.}\quad The proof uses the three equilibria of the accept--reject game described in Section \ref{sub:body} (see Lemma \ref{OA-lem:equilibria} in the Online Appendix). (R) If $(w,v_{0})\in g^{r}(p)$ and $z\leq w$ for some $z\in m_{a}(q)$ and some belief $q$, then there is an equilibrium in which every type rejects, the off-path posterior after acceptance is $q$, the agent's payoff vector is $w$, and the principal's payoff is $v_{0}$. (A) If $u\in m_{a}(p)$ and $w\leq u$ for some $w\in B_{g}$, then there is an equilibrium in which every type accepts and the agent's payoff vector is $u$. (C) If $u\in m^{e}_{a}(q^{A})\cap g^{r}_{a}(q^{R})$ and $p=\alpha q^{R}+(1-\alpha)q^{A}$ with $\alpha\in(0,1)$, then there is an equilibrium in which the agent's payoff vector is $u$.

No payoff vector of the mechanism belongs to $D(p,\bar{v})$. Indeed, if $z\in m_{a}(q)\cap D(p,\bar{v})$ for some belief $q$, then $z\leq w$ for some $(w,v_{0})\in g^{r}(p)$ with $v_{0}\leq \bar{v}$, and (R) gives an equilibrium with the principal's payoff $v_{0}\leq \bar{v}$, contrary to the choice of $m$. Moreover, $u_{\max}\notin D(p,\bar{v})$, because each element of $D(p,\bar{v})$ is at most $\kappa\mathbb{1}$. Consequently, $U_{\max}\subseteq\mathcal{R}(p,\bar{v})$.

\emph{Patched wall.}\quad Let
\[\Sigma=\{z\in\R^{T}:u'\in D(p,\bar{v})\text{ for every }u'\in\F\text{ with }u'\leq z\}\]
be the set of payoff vectors that dominate no feasible payoff vector outside $D(p,\bar{v})$, so that $\mathcal{R}(p,\bar{v})$ is the connected component of $\R^{T}\setminus(B_{g}\cup\Sigma)$ that contains $U_{\max}$. No element of $\Sigma$ dominates a payoff vector of the mechanism: if $u\in\Sigma$ and $z\leq u$ for some $z\in m^{e}_{a}(q)$ and some belief $q$, then the payoff vector $z'\in m_{a}(q)\subseteq\F$ of which $z$ is the enhancement satisfies $z'\leq u$, so $z'\in D(p,\bar{v})$, which is impossible.

Let $W=\partial\mathcal{R}(p,\bar{v})$. For $u\in\R^{T}$, let $\Delta_{\kappa}(u)$ be the set of beliefs that assign probability zero to every type $t$ with $u(t)>\kappa$. Define $L:W\rightrightarrows\Delta T$ by
\[L(u)=\begin{cases}L_{g}(u)&\text{if }u\notin\Sigma,\\ \Delta_{\kappa}(u)&\text{if }u\in\Sigma\setminus W_{g},\\ \operatorname{conv}(\Delta_{\kappa}(u)\cup L_{g}(u))&\text{if }u\in\Sigma\cap W_{g}.\end{cases}\]
On the part of $W$ outside $\Sigma$, the labels are those of the status quo game; on the rest, they are arbitrary beliefs that respect the support cap of a labelled wall.

\begin{lem}\label{lem:patched wall}
$W\setminus\Sigma\subseteq W_{g}$, and $(\mathcal{R}(p,\bar{v}),L)$ is a labelled wall.
\end{lem}

\begin{proof}
\emph{The set $\Sigma$ is closed.}\quad The set $D(p,\bar{v})$ is closed, because $g^{r}(p)$ is compact (Appendix \ref{app:closure}). Let $z\notin\Sigma$, so that $u\leq z$ for some $u\in\F\setminus D(p,\bar{v})$. Because $\F$ is closed under the addition of constants, there is $b\in\F$ with $b<z$. For small $\lambda>0$, the vector $u_{\lambda}=(1-\lambda)u+\lambda b$ is feasible, $u_{\lambda}<z$, and $u_{\lambda}\notin D(p,\bar{v})$. Every $z'$ close enough to $z$ satisfies $u_{\lambda}\leq z'$, and so $z'\notin\Sigma$.

\emph{The region.}\quad The set $\mathcal{R}(p,\bar{v})$ is a connected component of the open set $\R^{T}\setminus(B_{g}\cup\Sigma)$. Hence it is open, and $W\subseteq B_{g}\cup\Sigma$. It is a connected subset of $\R^{T}\setminus B_{g}$ that contains $U_{\max}$, so $\mathcal{R}(p,\bar{v})\subseteq\mathcal{R}$. A point of $W\setminus\Sigma$ therefore lies in $B_{g}\cap\operatorname{cl}\mathcal{R}=W_{g}$.

\emph{Property \ref{w:region}.}\quad Let $u>\kappa\mathbb{1}$ and $b\in\F$. The vector $b+c\mathbb{1}$ with $c=\min_{t}(u(t)-b(t))$ is feasible, it is below $u$, and one of its coordinates is larger than $\kappa$, so it does not belong to $D(p,\bar{v})$. Hence the cone $(\kappa,\infty)^{T}$ is a connected subset of $\R^{T}\setminus(B_{g}\cup\Sigma)$ that contains $U_{\max}$, and it lies in $\mathcal{R}(p,\bar{v})$. By the Wall Lemma, each element of $\mathcal{R}$ dominates an element of $B_{g}$, which is at least $-\kappa\mathbb{1}$. Because $\mathcal{R}(p,\bar{v})\subseteq\mathcal{R}$ is open, $u>-\kappa\mathbb{1}$ for each $u\in\mathcal{R}(p,\bar{v})$.

\emph{Property \ref{w:labels}.}\quad The values of $L$ are nonempty: $L_{g}(u)\neq\emptyset$ for $u\in W\setminus\Sigma\subseteq B_{g}$, and a point of $W\cap\Sigma$ has a coordinate at most $\kappa$, because $W$ is disjoint from the cone $(\kappa,\infty)^{T}$. They are convex, because $L_{g}(u)$ is convex (Lemma \ref{OA-lem:closure} in the Online Appendix). If $u(t)>\kappa$, then $q(t)=0$ for each $q\in\Delta_{\kappa}(u)$, by definition, and for each $q\in L_{g}(u)$ (Appendix \ref{app:closure}); the convex hull preserves this property.

It remains to show that $L$ has closed graph. Let $u_{j}\in W$ and $q_{j}\in L(u_{j})$ with $u_{j}\to u$ and $q_{j}\to q$. The correspondence $L_{g}$ has closed graph, because $g^{r}$ does, and $\Delta_{\kappa}(u_{j})\subseteq\Delta_{\kappa}(u)$ for large $j$. If $u_{j}\notin\Sigma$ for infinitely many $j$, then, along these $j$, $u_{j}\in W_{g}$ and $q_{j}\in L_{g}(u_{j})$, so $u\in W_{g}$ and $q\in L_{g}(u)\subseteq L(u)$. Otherwise, $u\in\Sigma$, because $\Sigma$ is closed. By Carath\'eodory's theorem, each $q_{j}$ is a convex combination of at most $n$ beliefs, each in $\Delta_{\kappa}(u_{j})$ or in $L_{g}(u_{j})$, the latter only if $u_{j}\in W_{g}$. Along a subsequence, the number of beliefs of each kind is fixed, and the weights and the beliefs converge. The limits of the beliefs of the first kind lie in $\Delta_{\kappa}(u)$. If beliefs of the second kind occur, then $u\in W_{g}$, and their limits lie in $L_{g}(u)$. In both cases, $q\in L(u)$.
\end{proof}

\begin{proof}[Proof of Proposition \ref{prop:upper}]
Apply the Crossing Lemma to the labelled wall of Lemma \ref{lem:patched wall}, the mechanism $m$, and the prior $p$. In each alternative, the point $u$ of the wall does not belong to $\Sigma$, and there is an equilibrium whose agent payoff vector lies in $\operatorname{cl}\mathcal{R}(p,\bar{v})$; recall that $W\subseteq\operatorname{cl}\mathcal{R}(p,\bar{v})$.

\emph{Alternative \ref{cs:reject}.}\quad Let $u\in W$ with $p\in L(u)$ and $z\in B_{m}$ with $z\leq u$. Then $u\notin\Sigma$, so $u\in W_{g}$ and $L(u)=L_{g}(u)$, and hence $(u,v_{0})\in g^{r}(p)$ for some $v_{0}$. Since $z\in m^{e}_{a}(q)$ for some $q$, there is $z'\in m_{a}(q)$ with $z'\leq z\leq u$, and (R) with $w=u$ gives an equilibrium with the agent's payoff vector $u$.

\emph{Alternative \ref{cs:accept}.}\quad Let $u\in m^{e}_{a}(p)\cap\operatorname{cl}\mathcal{R}(p,\bar{v})$. Since $p$ has full support, $u\in m_{a}(p)$. Since $\mathcal{R}(p,\bar{v})\subseteq\mathcal{R}$, either $u\in W_{g}\subseteq B_{g}$, or $u\in\mathcal{R}$ and the Wall Lemma gives $w\in W_{g}\subseteq B_{g}$ with $w\leq u$. In both cases (A) applies.

\emph{Alternative \ref{cs:cross}.}\quad Let $u\in W\cap m^{e}_{a}(q^{A})$, $q^{R}\in L(u)$, and $p=\alpha q^{R}+(1-\alpha)q^{A}$ with $\alpha\in[0,1]$. Then $u\notin\Sigma$, so $u\in W_{g}$ and $q^{R}\in L_{g}(u)$, that is, $u\in g^{r}_{a}(q^{R})$. If $\alpha\in(0,1)$, (C) gives an equilibrium with the agent's payoff vector $u$. If $\alpha=1$, then $q^{R}=p$, so $p\in L(u)$ and $u\in B_{m}$, and the argument for alternative \ref{cs:reject} applies. If $\alpha=0$, then $q^{A}=p$, so $u\in m^{e}_{a}(p)\cap\operatorname{cl}\mathcal{R}(p,\bar{v})$, and the argument for alternative \ref{cs:accept} applies.
\end{proof}

\subsection{Lower bound}

\emph{The attainable region.}\quad Fix $\bar{v}\in\R$. Let $\mathcal{N}=\{u'\in\interior\F:u'\geq u_{\max}\}$, a convex set that contains $u_{\max}$ and is disjoint from $B_{g}\cup D(p,\bar{v})$, because each element of $B_{g}\cup D(p,\bar{v})$ has a coordinate at most $\kappa$. The attainable region $\hat{\mathcal{R}}(p,\bar{v})$ is the connected component of $\interior\F\setminus(B_{g}\cup D(p,\bar{v}))$ that contains $\mathcal{N}$. It is contained in $\mathcal{R}(p,\bar{v})$, because it is a connected subset of $\{u\notin B_{g}:u\geq u'\text{ for some }u'\in\F\setminus D(p,\bar{v})\}$, each of its points being its own feasible minorant, and it meets $\mathcal{R}(p,\bar{v})$.

Fix $u\in\hat{\mathcal{R}}(p,\bar{v})$. I construct a continuous mechanism $m$ such that the principal's payoff is at least $\min\{v^{*}(u;p),\bar{v}\}$ in every equilibrium of $C(m,g)(p)$. Because $m$ is virtually implementable (Theorem \ref{thm:virtual}), $V(p)\geq\min\{v^{*}(u;p),\bar{v}\}$ (Lemma \ref{OA-lem:limits} in the Online Appendix), and the supremum over $u$ and $\bar{v}$ is the lower bound.

\emph{Mechanism.}\quad Since $\hat{\mathcal{R}}(p,\bar{v})$ is open and connected, it contains a smooth path $\gamma$ without self-intersections from $\gamma(1)=u$ to some $\gamma(0)=u'\in\mathcal{N}$; because $\mathcal{N}$ is closed under the addition of positive constants, we can take $u'$ above the rest of the path and let the path end with a diagonal segment. Let $d_{p}=\min_{t}p(t)$ and $\mu(q)=\max\{0,1-2|q-p|/d_{p}\}$, so that $\mu(p)=1$ and $\mu(q)=0$ for $q$ without full support. The payoffs $\gamma(\mu(q))$ are constant on spheres around $p$, so I perturb them: $m^{0}(q)=\gamma(\mu(q))+\eta R_{\mu(q)}(p-q)$, where $\eta>0$ is small and the rotation $R_{s}$ turns belief differences orthogonally to the path at $\gamma(s)$, depends continuously on $s$ (for example, by parallel transport along the path), and is the identity on the diagonal segment. Then $m^{0}$ maps the spheres around $p$ onto disjoint small spheres around the path, so it is injective; $m^{0}(p)=u$; $m^{0}(q)\in\hat{\mathcal{R}}(p,\bar{v})$ for all $q$; and $m^{0}(q)=u'+\eta(p-q)>\kappa\mathbb{1}$ for $q$ without full support. Moreover, each type gets more at a belief that excludes him than at any belief that does not.

The mechanism is the continuous function $m(q)=(m^{0}(q),v^{*}(m^{0}(q);q))$. It is continuous, because $v^{*}$ is continuous on $\F\times\Delta T$ (Lemma \ref{OA-lem:environment} in the Online Appendix), and it belongs to $\M$.

\emph{Properties.}\quad The mechanism has properties (i)--(iii) of Section \ref{sec:lower bound}. Property (i) holds because $m^{0}(p)=u$. For (ii), let $y\in m^{e}_{a}(q)\cap m^{e}_{a}(q')$. If some type $t$ belongs to the support of $q$ but not of $q'$, then $y(t)=m^{0}(q)(t)<m^{0}(q')(t)\leq y(t)$, which is impossible. Hence, the supports are equal, and $m^{0}(q)$ and $m^{0}(q')$ coincide on the common support. Then $q=q'$: by injectivity, if the support is full, and because $m^{0}(q)=u'+\eta(p-q)$, otherwise. For (iii), let $y\in m^{e}_{a}(q)\cap B_{g}$. The belief $q$ does not have full support, as $\hat{\mathcal{R}}(p,\bar{v})$ is disjoint from $B_{g}$. Then $y\geq m^{0}(q)>\kappa\mathbb{1}$, which is impossible, because each element of the body has a coordinate at most $\kappa$.

\emph{Equilibria.}\quad Consider an equilibrium of $C(m,g)(p)$ with payoffs $(y,v)$. If some type accepts, then, by the argument of Section \ref{sec:lower bound}, every type accepts, $y=u$, and $v=v^{*}(u;p)$. Such an equilibrium exists by the Wall Lemma. If every type rejects, then $(y,v)\in g^{r}(p)$ (Lemma \ref{OA-lem:equilibria} in the Online Appendix). Acceptance leads to an off-path belief $q$ with $y\geq m^{0}(q)$, so $m^{0}(q)\in D(p,v)\setminus D(p,\bar{v})$, and $v>\bar{v}$.

\section{Proof of Theorem \ref{thm:delayed}}\label{app:delayed}\label{app:retraction IC}

Throughout this appendix, Assumption \ref{ass:interior} holds. 
For $z\in\interior\F+\R^{T}_{+}$, that is, for $z$ that dominates an interior point of $\F$, let
\[
r(z)=\max\left\{ w\in\F:w\leq z\right\}
\]
be the greatest feasible payoff vector below $z$. Such a vector exists because $\F$ is closed under coordinatewise maxima (Appendix \ref{app:closure}). In particular, $r(z)=z$ for $z\in\F$.

\begin{lem}\label{lem:retraction IC}
The map $r$ is continuous on $\interior\F+\R^{T}_{+}$. Moreover, if $r(z)\in B_{g}$, then $z\in B_{g}$.
\end{lem}

\begin{proof}
For continuity, let $z_{n}\to z$ in $\interior\F+\R^{T}_{+}$ and $w=r(z)$. Pick $b\in\interior\F$ with $b\leq z$ and $\eta>0$ with $b-\eta\mathbb{1}\in\F$. The sequence $r(z_{n})$ is bounded, because $b-\eta\mathbb{1}\leq r(z_{n})\leq z_{n}$ for all large $n$. Any limit point $y$ of $r(z_{n})$ lies in $\F$ and satisfies $y\leq z$, so $y\leq w$. For the reverse inequality, fix $\lambda\in(0,1)$. The vector $w_{\lambda}=\lambda w+(1-\lambda)(b-\eta\mathbb{1})$ lies in $\F$, by convexity, and $w_{\lambda}(t)<w(t)\leq z(t)$ for every $t$, because $b(t)\leq r(z)(t)=w(t)$. Hence $w_{\lambda}\leq z_{n}$ for all large $n$, so $r(z_{n})\geq w_{\lambda}$, and $y\geq w_{\lambda}$. Letting $\lambda\to1$ gives $y\geq w$. Thus every limit point of $r(z_{n})$ equals $w$, and $r(z_{n})\to w$.

For the last part, let $r(z)\in B_{g}$. Then $(r(z),v)\in g^{e}(q)$ for some $q$ and $v$ (Lemma \ref{OA-lem:closure}(iii) in the Online Appendix), so $r(z)\geq w$ with equality on $\supp q$ for some $w\in g_{a}(q)$, and $w\in\interior\F$ by Assumption \ref{ass:interior}. It is enough to show that $z(t)=w(t)$ for each $t\in\supp q$: then $z\geq w$ with equality on $\supp q$, so $z\in g^{e}_{a}(q)\subseteq B_{g}$. Suppose, by contradiction, that $z(t)>w(t)$ for some $t\in\supp q$. For small $\epsilon>0$, the vector $w'=w+\epsilon e_{t}$ lies in $\interior\F$ and satisfies $w'\leq z$, because $w\leq z$ and $w(t)+\epsilon<z(t)$. Then $r(z)\vee w'\in\F$ and $r(z)\vee w'\leq z$, so $r(z)\vee w'\leq r(z)$ by maximality, and $w(t)+\epsilon=w'(t)\leq r(z)(t)=w(t)$, a contradiction.
\end{proof}

\begin{lem}\label{lem:delayed regions}
For each $\bar{v}\in\R$, $r$ maps $\mathcal{R}(p,\bar{v})$ into itself, and $\mathcal{R}(p,\bar{v})\cap\interior\F\subseteq\hat{\mathcal{R}}(p,\bar{v})$.
\end{lem}

\begin{proof}
By the Wall Lemma, each $u\in\mathcal{R}(p,\bar{v})\subseteq\mathcal{R}$ dominates an element of the body, hence a point of $\interior\F$, so $r(u)$ is defined. Take a path $\gamma$ in $\mathcal{R}(p,\bar{v})$ from $u$ to $z=u_{\max}+\mathbb{1}$. The path $r\circ\gamma$ avoids $B_{g}$, by Lemma \ref{lem:retraction IC}, and the set $\Sigma$ of Appendix \ref{app:MDwC regular}: if $r(\gamma(s))\in\Sigma$, then the feasible vector $r(\gamma(s))$ lies in $D(p,\bar{v})$, and so does every feasible vector below $\gamma(s)$, because it lies below $r(\gamma(s))$; then $\gamma(s)\in\Sigma$. Since $r(z)=z$, the path joins $r(u)$ to $z$ in $\R^{T}\setminus(B_{g}\cup\Sigma)$, and $r(u)\in\mathcal{R}(p,\bar{v})$.

A feasible vector in $D(p,\bar{v})$ belongs to $\Sigma$, so $\mathcal{R}(p,\bar{v})\cap\interior\F$ is disjoint from $B_{g}\cup D(p,\bar{v})$. Let $u\in\mathcal{R}(p,\bar{v})\cap\interior\F$ and $c\in\interior\F$. The path $r\circ\gamma$ starts at $r(u)=u$ and is a compact subset of the open set $\mathcal{R}(p,\bar{v})$. For small $\lambda>0$, the path $(1-\lambda)(r\circ\gamma)+\lambda c$ and the segment from $u$ to its starting point lie in $\mathcal{R}(p,\bar{v})\cap\interior\F$, and they join $u$ to a point of $\interior\F$ above $u_{\max}$. Hence $u\in\hat{\mathcal{R}}(p,\bar{v})$.
\end{proof}

Fix $\bar{v}$ and $u\in\operatorname{cl}\mathcal{R}(p,\bar{v})\cap\F$, and let $u_{n}\in\mathcal{R}(p,\bar{v})$ with $u_{n}\to u$. By the Wall Lemma, $u$ dominates an element of the body, hence a point of $\interior\F$, so $r(u_{n})\to r(u)=u$ by Lemma \ref{lem:retraction IC}. By Lemma \ref{lem:delayed regions}, $r(u_{n})\in\mathcal{R}(p,\bar{v})\cap\F$. Because $\mathcal{R}(p,\bar{v})$ is open and $\F$ is convex, for $c\in\interior\F$ there is $\lambda_{n}\in(0,1/n)$ with $(1-\lambda_{n})r(u_{n})+\lambda_{n}c\in\mathcal{R}(p,\bar{v})\cap\interior\F\subseteq\hat{\mathcal{R}}(p,\bar{v})$. These points converge to $u$, so condition \eqref{eq:regions coincide} holds. The Theorem follows from Propositions \ref{prop:upper} and \ref{prop:lower}. 

\section{Proof of Theorem \ref{thm:MDwC monotonic}}\label{app:nondominance}

The upper bound is \eqref{eq:upper bound R}. For the lower bound, let $u\in\operatorname{cl}\mathcal{R}\cap\F$. By Nondominance and the continuity of $v^{*}(\cdot;p)$, it is enough to consider $u\in\mathcal{R}$ that is the payoff vector of a strictly incentive compatible allocation $\chi$ (Appendix \ref{app:closure}). Suppose that the principal offers $\chi$ as a menu. Each type $t$ who accepts obtains $u(t)$ at each belief. Hence, in each equilibrium, the agent's payoff vector $y$ satisfies $y\geq u$, and $y\in\mathcal{R}$ by Nondominance. If the offer is rejected with positive probability, then $y\in B_{g}$, a contradiction. Hence every type accepts, and the principal obtains her payoff from $\chi$ at $p$.

\clearpage
\setcounter{section}{0}
\setcounter{lem}{0}
\setcounter{prop}{0}
\setcounter{assumption}{0}
\setcounter{figure}{0}
\setcounter{defn}{0}
\setcounter{example}{0}
\setcounter{equation}{0}
\renewcommand{\thesection}{OA.\arabic{section}}
\renewcommand{\thelem}{OA.\arabic{lem}}
\renewcommand{\theprop}{OA.\arabic{prop}}
\renewcommand{\theassumption}{OA.\arabic{assumption}}
\renewcommand{\thefigure}{OA.\arabic{figure}}
\renewcommand{\thedefn}{OA.\arabic{defn}}
\renewcommand{\theexample}{OA.\arabic{example}}
\renewcommand{\theequation}{OA.\arabic{equation}}
\renewcommand{\theHsection}{OA.\arabic{section}}
\renewcommand{\theHlem}{OA.\arabic{lem}}
\renewcommand{\theHprop}{OA.\arabic{prop}}
\renewcommand{\theHassumption}{OA.\arabic{assumption}}
\renewcommand{\theHfigure}{OA.\arabic{figure}}
\renewcommand{\theHdefn}{OA.\arabic{defn}}
\renewcommand{\theHexample}{OA.\arabic{example}}
\renewcommand{\theHequation}{OA.\arabic{equation}}
\markboth{ONLINE APPENDIX}{ONLINE APPENDIX}
{\centering\large\scshape Online Appendix\par}
\bigskip
\noindent This Online Appendix contains the calculations for the insurance example of Section \ref{sub:intro example}, standard lemmas on the revelation closure, on the equilibria of the accept--reject game, and on the environment (Section \ref{OA-app:online closure}), the details of the discussion of quasi-linear payoffs in Section \ref{sec:quasi-linear}, and an example in which the upper bound fails without cheap talk (Section \ref{sec:cheap talk}). References to lemmas, definitions, and sections of the paper use the numbering of the paper. The conventions of Appendix \ref{app:closure} of the paper are in force.

\section{The entrant's optimal policy in the insurance example}\label{OA-app:online insurance}

This section verifies the statements at the end of Section \ref{sub:intro example}.

\subsection{Setup}

The low-risk type has prior probability $p$. The standard policy has values $u_l<u_h$ and costs $c_l<c_h<u_l$. Let $d=u_h-u_l$, $\Delta c=c_h-c_l$, and $s_l=u_l-c_l$. At the belief $q$, the zero-profit premium is $\pi(q)=c_h-q\Delta c$, and the market payoffs are $(u_l-\pi(q),u_h-\pi(q))$. Let $U^p=(U^p_l,U^p_h)$ be the market payoffs at the prior (the \priorcol{} dot).

The entrant can give each type a lottery over five options, together with a premium:
\begin{center}
\begin{tabular}{lccc}
 & value $(l,h)$ & cost $(l,h)$ & gap \\ \hline
other product & $(b,0)$ & $(0,0)$ & $-b$ \\
no insurance & $(0,0)$ & $(0,0)$ & $0$ \\
standard policy & $(u_l,u_h)$ & $(c_l,c_h)$ & $d$ \\
standard policy with a test & $(u_l,(1-\rho)u_h)$ & $(c_l,(1-\rho)c_h)$ & $d-\rho u_h$ \\
policy with service & $(u_l+a_l,u_h+a_h)$ & $(c_l+k,c_h+k)$ & $d+a_h-a_l$
\end{tabular}
\end{center}
where $b>0$, $k\geq0$, and $\rho\in[0,1)$. The \emph{gap} is the value to $h$ minus the value to $l$. An agent who takes the policy with a test pays the premium and is tested. The test is positive with probability $\rho$ for the high-risk type and never for the low-risk type, and a positive test voids the policy. The case without a test is $\rho=0$. Let $d_\rho=d-\rho u_h$, and suppose that $d_\rho>-b$.

Let $U_\theta$ be the payoff of type $\theta$, let $S_\theta$ be the expected surplus (value minus cost) of his lottery, and let $g_l$ be the expected gap of the low-risk type's lottery. A high-risk agent who takes the low-risk type's offer obtains $U_l+g_l$, so his incentive constraint is
\begin{equation}\label{OA-eq:insurance IC}
U_h\geq U_l+g_l.
\end{equation}
The entrant's profit is
\begin{equation}\label{OA-eq:insurance profit}
v=pS_l+(1-p)S_h-pU_l-(1-p)U_h .
\end{equation}
Because $g_l\geq-b$, each feasible payoff vector satisfies $U_h\geq U_l-b$. The IR region of Figure \ref{fig:insurance} consists of the payoffs with $U_h>\max\{u_h-c_h,U^p_l-b\}$ and either
\[
\text{(i) } U_l>U^p_l \text{ and } U_h-U_l<d,\qquad\text{or}\qquad \text{(ii) } U_l>s_l .
\]
Indeed, a payoff vector with $U_h\leq U^p_l-b$ dominates only feasible vectors below $U^p$. The guaranteed profit is the supremum of \eqref{OA-eq:insurance profit} over the IC allocations with payoffs in this region.

The target payoff of Theorem \ref{thm:delayed} plays no role, and a menu is sufficient. Indeed, the entrant earns $0$ after a rejection at each belief, so the modified region is the same for each target payoff $\bar{v}\geq0$. Next, let $\chi$ be a strictly incentive compatible allocation with payoffs $(U_l,U_h)$ in the interior of the IR region, and suppose that the entrant offers the menu $\{\chi(l),\chi(h)\}$. Every type accepts in every equilibrium. To see this, suppose that the offer is rejected with positive probability, and let $(x,x+d)$ be the market payoffs at the belief after the rejection. If the low-risk type rejects with positive probability, then $x\geq U_l$, so the payoffs are in region (i), and $x+d>U_h$. Then, the high-risk type rejects with probability $1$, the probability of the low-risk type after the rejection is at most $p$, and $x\leq U^p_l<U_l$, a contradiction. If only the high-risk type rejects, the market gives him $u_h-c_h<U_h$.

\subsection{Optimal policy}

The derivation applies to the parameters that satisfy the following inequalities.
\begin{enumerate}[label=(C\arabic*)]
\item\label{OA-ins:service} $a_h\geq k$ and $a_h>a_l$: the service has the highest surplus for the high-risk type and the largest gap.
\item\label{OA-ins:standard} $p(s_l-b)\geq(1-p)(d_\rho+b)$: a unit of gap from the policy with a test adds more to the low-risk type's surplus than to the high-risk type's rent.
\item\label{OA-ins:no service} $p(a_l-k)<(1-p)(a_h-a_l+\rho u_h)$: a unit of gap from the service adds less.
\item\label{OA-ins:above} $\rho u_h<p\Delta c$: the high-risk type's payoff at the optimum is higher than his market payoff at the belief $0$.
\item\label{OA-ins:region} $p\max\{a_l-k,0\}\leq(1-p)(s_l-b-U^p_h+\rho u_h)$: region (ii) does not contain better allocations.
\end{enumerate}

\begin{prop}\label{OA-prop:insurance}
Suppose that \ref{OA-ins:service}--\ref{OA-ins:region} hold. Then the entrant's guaranteed profit is
\[
V_\rho=(1-p)(a_h-k)+(1-p)\rho u_h ,
\]
and it is approached by the allocations with payoffs close to $\big(U^p_l,U^p_h-\rho u_h\big)$, in which the low-risk type receives the standard policy with a test and the high-risk type receives the policy with the service.
\end{prop}

With a test, $\rho>0$, the high-risk type obtains less than his market payoff at the prior, and the payoff vector lies on the segment below the \priorcol{} dot.

\begin{proof}
By \ref{OA-ins:service}, it is optimal to give the high-risk type the policy with the service: this maximizes $S_h$, and the largest gap makes the low-risk type's incentive constraint as slack as possible. Hence $S_h=s_h$, where $s_h=u_h+a_h-c_h-k$.

Let $S(g)$ be the largest surplus of a lottery of the low-risk type with the expected gap $g$. The function $S$ is concave. It is linear on $[-b,d_\rho]$ with the slope $(s_l-b)/(d_\rho+b)$, between the other product and the policy with a test, and its slope above $d_\rho$ is at most $\max\{a_l-k,0\}/(a_h-a_l+\rho u_h)$, the slope between the policy with a test and the service. By \eqref{OA-eq:insurance IC},
\[
v\leq\big[pS(g_l)-(1-p)g_l\big]-U_l+(1-p)s_h .
\]
The bracket is maximized at $g_l=d_\rho$, by \ref{OA-ins:standard} and \ref{OA-ins:no service}. In region (i), $U_l>U^p_l$, and so
\[
v<p(s_l-U^p_l)+(1-p)\big(s_h-U^p_l-d_\rho\big)=V_\rho ,
\]
where the equality follows from $U^p_l+d_\rho=U^p_h-\rho u_h$, $s_l-U^p_l=(1-p)\Delta c$, and $s_h-U^p_h=a_h-k-p\Delta c$. The bound is approached by strictly incentive compatible allocations with payoffs in region (i): the low-risk type receives the policy with a test, mixed with a small probability of the other product if $\rho=0$, so that $g_l<d$, and the payoffs are such that $U_l>U^p_l$, $U_h>U_l+g_l$, and both inequalities are close to equalities. Then $U_h>\max\{u_h-c_h,U^p_l-b\}$, by \ref{OA-ins:above} and $d_\rho>-b$.

In region (ii), $U_l>s_l$, so $U_h>s_l-b$, and $S_l\leq s_l+\max\{a_l-k,0\}$. Hence
\[
v<p\max\{a_l-k,0\}+(1-p)\big(s_h-s_l+b\big)\leq V_\rho ,
\]
where the second inequality follows from \ref{OA-ins:region}.
\end{proof}

The values of Figure \ref{fig:insurance}, $p=0.45$, $(u_l,u_h)=(5,5.5)$, $(c_l,c_h)=(0,4.5)$, $(a_l,a_h)=(0.1,2)$, $k=0.05$, $b=0.8$, and $\rho=1/5$, satisfy \ref{OA-ins:service}--\ref{OA-ins:region}. Then $U^p=(2.525,3.025)$, the optimal payoffs are close to $(2.525,1.925)$, and $V_\rho\approx1.68$.
\section{Revelation closure, equilibria, and the environment}\label{OA-app:online closure}

This section formalizes and provides (standard) proofs behind various claims that are made throughout the paper. Section \ref{OA-app:online revelation} concerns the revelation closure of the status quo game, Section \ref{OA-app:online equilibria} the equilibria of the accept--reject game, and Section \ref{OA-app:online environment} the set of feasible payoffs and the conditional problem.

\subsection{Revelation closure}\label{OA-app:online revelation}

The lemma justifies the replacement of the status quo game $g$ by its revelation closure $g^{r}$ (Section \ref{sub:revelation}). Let $(g^{r})^{r}$ be the revelation closure of $g^{r}$, defined as $g^{r}$ in Section \ref{sub:revelation} with $g^{r}$ in place of $g$.

\begin{lem}\label{OA-lem:closure}
(i) $(g^{r})^{r}=g^{r}$, and, for each $u$, the set $\{q:u\in g^{r}_{a}(q)\}$ is convex. (ii) $g^{r}$ contains $g$, has a closed graph and nonempty values, and is enhanced. (iii) For each $u\in\R^{T}$, $(u,v)\in g^{r}(q)$ for some $(q,v)$ if and only if $(u,v')\in g^{e}(q')$ for some $(q',v')$. (iv) The body $B_{g}$ is closed.
\end{lem}

\begin{proof}
\emph{Part (i).}\quad Fix $u\in\R^{T}$. By the definition of $g^{r}$, the set of pairs $(q,v)$ with $(u,v)\in g^{r}(q)$ is the convex hull of the set of pairs $(q,v)$ with $(u,v)\in g^{e}(q)$. Convex hulls are idempotent, and $g^{r}$ is enhanced by part (ii), so $(g^{r})^{r}=g^{r}$. The set $\{q:u\in g^{r}_{a}(q)\}$ is the projection of this convex hull on beliefs, hence it is convex. By Carath\'eodory's theorem, applied in $\Delta T\times\R$, every element of the convex hull is a convex combination of at most $N=|T|+2$ pairs $(q,v)$ with $(u,v)\in g^{e}(q)$; in what follows, splits have exactly $N$ branches, allowing repetitions.

\emph{Part (ii): nonemptiness and enhancement.}\quad $g(q)\subseteq g^{e}(q)\subseteq g^{r}(q)$, so $g^{r}$ contains $g$ and is nonempty-valued. For enhancement, let $(u,v)\in g^{r}(q)$ with branches $(\lambda_{i},q_{i},v_{i})$, and let $u''\geq u$ with $u''(t)=u(t)$ for $t\in\supp q$. For each branch with $\lambda_{i}>0$, $\supp q_{i}\subseteq\supp q$, so $u''(t)=u(t)$ for $t\in\supp q_{i}$, and $(u'',v_{i})\in g^{e}(q_{i})$ because $g^{e}$ is enhanced; hence $(u'',v)\in g^{r}(q)$.

\emph{Part (ii): closed graph.}\quad The graph of $g$ is closed and bounded, hence compact. Let $(q^{k},u^{k},v^{k})$ be a sequence in the graph of $g^{r}$ converging to $(q,u,v)$, with branches $(\lambda_{i}^{k},q_{i}^{k},v_{i}^{k})_{i\leq N}$ and, for each branch, a witness $(y_{i}^{k},v_{i}^{k})\in g(q_{i}^{k})$ with $u^{k}\geq y_{i}^{k}$ and $u^{k}(t)=y_{i}^{k}(t)$ for $t\in\supp q_{i}^{k}$. All branch data lie in compact sets, so, along a subsequence, $(\lambda_{i}^{k},q_{i}^{k},v_{i}^{k},y_{i}^{k})\to(\lambda_{i},q_{i},v_{i},y_{i})$ with $(y_{i},v_{i})\in g(q_{i})$, $u\geq y_{i}$, and, since $\supp q_{i}\subseteq\supp q_{i}^{k}$ for large $k$, $u(t)=y_{i}(t)$ for $t\in\supp q_{i}$. Hence $(u,v_{i})\in g^{e}(q_{i})$ for each $i$, $q=\sum_{i}\lambda_{i}q_{i}$, $v=\sum_{i}\lambda_{i}v_{i}$, and $(u,v)\in g^{r}(q)$. Hence, the graph of $g^{r}$ is closed.

\emph{Part (iii).}\quad If $(u,v)\in g^{r}(q)$ with branches $(\lambda_{i},q_{i},v_{i})$, then $(u,v_{1})\in g^{e}(q_{1})$. The converse holds because $g^{e}(q')\subseteq g^{r}(q')$.

\emph{Part (iv).}\quad Let $u^{k}\in B_{g}$ converge to $u$. By part (iii), there are beliefs $q^{k}$ and witnesses $(y^{k},v^{k})\in g(q^{k})$ with $u^{k}\geq y^{k}$ and $u^{k}(t)=y^{k}(t)$ for $t\in\supp q^{k}$. Along a subsequence, $(q^{k},y^{k},v^{k})\to(q,y,v)$ with $(y,v)\in g(q)$, and, as in the proof of part (ii), $u\geq y$ with equality on $\supp q$. Hence $(u,v)\in g^{e}(q)$, and $u\in B_{g}$.
\end{proof}

\subsection{Equilibria of the accept--reject game}\label{OA-app:online equilibria}

Let $m\in\M$, and let $m^{r}$ be the revelation closure of $m$, defined as $g^{r}$ with $m$ in place of $g$. Recall that the prior $p$ has full support. The first lemma describes the equilibria of the accept--reject game. In its statement, $\alpha$ is the probability of a rejection, and $q^{R}$ and $q^{A}$ are the expected posteriors after a rejection and after an acceptance.

\begin{lem}\label{OA-lem:equilibria}
$(u,v)\in C(m,g)(p)$ if and only if there are $\alpha\in[0,1]$, beliefs $q^{A}$ and $q^{R}$, and $v^{A},v^{R}\in\R$ such that $p=\alpha q^{R}+(1-\alpha)q^{A}$, $v=\alpha v^{R}+(1-\alpha)v^{A}$, and
\begin{enumerate}[label=(\alph*)]
\item if $\alpha>0$, then $(u,v^{R})\in g^{r}(q^{R})$, and if $\alpha<1$, then $(u,v^{A})\in m^{r}(q^{A})$;
\item if $\alpha=1$, then $y\leq u$ for some belief $q$ and some $y\in m_{a}(q)$, and if $\alpha=0$, then $c\leq u$ for some belief $q$ and some $c\in g_{a}(q)$.
\end{enumerate}
\end{lem}

\begin{proof}
\emph{Necessity.}\quad Fix an equilibrium with payoffs $(u,v)$, and let $\alpha$ be the probability of a rejection. A public history $h$ consists of a decision and a message, and it is followed by the posterior $q(h)$. Suppose that $\alpha>0$. After a rejection history $h$, the continuation payoffs are some $(c_{h},v_{h})\in g(q(h))$. Each type can choose $h$, so $u\geq c_{h}$. For almost every rejection history $h$, the types in $\supp q(h)$ choose $h$ optimally, so $u(t)=c_{h}(t)$ for each $t\in\supp q(h)$. Hence $(q(h),v_{h})$ belongs to the set $S=\{(q,v'):(u,v')\in g^{e}(q)\}$, which is compact, because the graph of $g$ is compact. Let $(q^{R},v^{R})$ be the expectation of $(q(h),v_{h})$ over the rejection histories. It belongs to the convex hull of $S$, which is compact, that is, $(u,v^{R})\in g^{r}(q^{R})$. The same argument applies to $m$ if $\alpha<1$, and the two equalities hold because the posterior is, on average, equal to the prior. If $\alpha=1$, an acceptance is followed by some belief $q$ and some continuation payoffs $y\in m_{a}(q)$, and no type gains from the acceptance, so $y\leq u$. The case $\alpha=0$ is analogous.

\emph{Sufficiency.}\quad Suppose that $\alpha>0$, and let $(\lambda_{i},q_{i},v_{i})$ be the branches of a split of $(u,v^{R})\in g^{r}(q^{R})$, with $(c_{i},v_{i})\in g(q_{i})$ such that $u\geq c_{i}$, with equality on $\supp q_{i}$. Type $t$ rejects with the message $i$ with probability $\alpha\lambda_{i}q_{i}(t)/p(t)$. Then, the posterior after this history is $q_{i}$, and the continuation payoffs are $(c_{i},v_{i})$. The acceptance histories are defined in the same way from a split of $(u,v^{A})\in m^{r}(q^{A})$ if $\alpha<1$. The probabilities add up to $1$ for each type, because $p=\alpha q^{R}+(1-\alpha)q^{A}$. Each type $t$ obtains $u(t)$ after each history that he chooses with positive probability, and at most $u(t)$ after any other history on the path. A history off the path is followed by the belief and the continuation payoffs of a history on the path with the same decision, if there is one, and by the belief and the payoffs of part (b), otherwise. The principal's payoff is $\alpha v^{R}+(1-\alpha)v^{A}=v$.
\end{proof}

The second lemma shows that the equilibrium payoffs of the accept--reject game are preserved in the limit. Its last part is used in the proof of Proposition \ref{prop:lower}.

\begin{lem}\label{OA-lem:limits}
(i) The set $C(m,g)(p)$ is nonempty and compact. (ii) Let $m_{n}\in\M$ be mechanism correspondences whose graphs approach the graph of $m$ (Section \ref{sub:Mechanisms}), and let $(u_{n},v_{n})\in C(m_{n},g)(p)$. Then the sequence $(u_{n},v_{n})$ is bounded, and each of its limit points belongs to $C(m,g)(p)$. (iii) If $m$ is virtually implementable and the principal's payoff is at least $v$ in every equilibrium of $C(m,g)(p)$, then $V(p)\geq v$.
\end{lem}

\begin{proof}
\emph{Part (ii).}\quad The graph of $m$ is compact, so the graphs of $m_{n}$ are uniformly bounded. In an equilibrium, each type accepts or rejects with positive probability, so his payoff is a coordinate of an agent payoff vector of $m_{n}$ or of $g$, and the principal's payoff is an average of her payoffs in $m_{n}$ and in $g$. Hence $(u_{n},v_{n})$ is bounded.

Let $(u_{n},v_{n})\to(u,v)$, and let $(\alpha_{n},q^{A}_{n},q^{R}_{n},v^{A}_{n},v^{R}_{n})$ be as in Lemma \ref{OA-lem:equilibria}; along a subsequence, they converge to some $(\alpha,q^{A},q^{R},v^{A},v^{R})$, which satisfies the two equalities. If $\alpha>0$, then $(u,v^{R})\in g^{r}(q^{R})$, because $g^{r}$ has closed graph (Lemma \ref{OA-lem:closure}). If $\alpha<1$, then $(u,v^{A})\in m^{r}(q^{A})$, by the argument of the proof of Lemma \ref{OA-lem:closure}(ii), in which the witnesses belong to the graphs of $m_{n}$ and their limits belong to the graph of $m$. Suppose that $\alpha=1$. For each $n$, there are a belief $q_{n}$ and $y_{n}\in(m_{n})_{a}(q_{n})$ with $y_{n}\leq u_{n}$: a witness of a branch of the split if $\alpha_{n}<1$, and the payoffs of part (b) if $\alpha_{n}=1$. A limit point $y$ of $y_{n}$ belongs to $m_{a}(q)$ for some $q$, and $y\leq u$. The case $\alpha=0$ is analogous, with $g$ in place of $m_{n}$. By Lemma \ref{OA-lem:equilibria}, $(u,v)\in C(m,g)(p)$.

\emph{Part (i).}\quad Compactness is part (ii) with $m_{n}=m$. For nonemptiness, apply the Crossing Lemma to the labelled wall $(\mathcal{R},L_{g})$ and to $m$. Each alternative gives the data of Lemma \ref{OA-lem:equilibria}, as in Section \ref{sub:body} and in the proof of Proposition \ref{prop:upper}.

\emph{Part (iii).}\quad Let $m_{n}$ be implementable mechanism correspondences whose graphs approach the graph of $m$, and let $(u_{n},v_{n})\in C(m_{n},g)(p)$ be an equilibrium with the lowest payoff of the principal. Then $V(p)\geq v_{n}$ for each $n$. By part (ii), a subsequence of $(u_{n},v_{n})$ converges to an element $(u',v')$ of $C(m,g)(p)$, and $V(p)\geq v'\geq v$.
\end{proof}

\subsection{Environment}\label{OA-app:online environment}

The lemma collects the properties of the environment stated in Section \ref{sub:Environment}.

\begin{lem}\label{OA-lem:environment}
The sets $\F(q)$ and $\F$ are closed and convex. For each feasible $u$, the maximum in the definition of $v^{*}(u;q)$ is attained. The function $v^{*}$ is continuous on $\F\times\Delta T$.
\end{lem}

\begin{proof}
For an allocation $\chi$, let $u_{\chi}(t)=u(\chi(t),t)$ and $V_{\chi}(t)=v(\chi(t),t)$. The set of incentive compatible allocations is a polyhedron, because $X_{0}$ is a polytope and the payoffs are affine. Hence the set $G=\{(u_{\chi},V_{\chi}):\chi\text{ is incentive compatible}\}\subseteq\R^{T}\times\R^{T}$ is a polyhedron, and so are its images $\F(q)$ and $\F$ under linear maps. In particular, they are closed and convex.

Burning money lowers the principal's payoff and does not affect the agent, so the maximum in the definition of $v^{*}(u;q)$ can be taken over the allocations without burning. Let $s=u_{0}+v_{0}$ and, for $u\in\F$, let $A(u)$ be the set of profiles $x:T\to X_{0}$ such that $u(t)\geq u(t')+u_{0}(x(t'),t)-u_{0}(x(t'),t')$ for all types $t$ and $t'$. These are the profiles of the incentive compatible allocations with agent payoffs $u$, and
\[
v^{*}(u;q)=\max_{x\in A(u)}\sum_{t}q(t)\big[s(x(t),t)-u(t)\big].
\]
The set $A(u)$ is compact, so the maximum is attained, and $|v^{*}(u;q)|\leq\bar{s}+|u|$, where $\bar{s}$ is the maximum of $|s|$. The function $v^{*}(\cdot;q)$ is concave, because $G$ is convex. The function $v^{*}(u;\cdot)$ is a maximum of linear functions with bounded coefficients, so it is continuous.

Let $(u_{n},q_{n})\to(u,q)$ in $\F\times\Delta T$ with $u_{n}\neq u$. First, let $x_{n}\in A(u_{n})$ attain the maximum for $(u_{n},q_{n})$. Each limit point of $x_{n}$ belongs to $A(u)$, so $\limsup_{n}v^{*}(u_{n};q_{n})\leq v^{*}(u;q)$. Second, because $\F$ is a polyhedron, there is $\delta>0$ such that $w_{n}=u+\delta(u_{n}-u)/|u_{n}-u|\in\F$ for all large $n$: the linear inequalities that define $\F$ and hold with equality at $u$ hold along the ray from $u$ through $u_{n}$, and the remaining ones hold close to $u$. Then $u_{n}=(1-\lambda_{n})u+\lambda_{n}w_{n}$ with $\lambda_{n}=|u_{n}-u|/\delta\to0$, and, by concavity,
\[
v^{*}(u_{n};q_{n})\geq(1-\lambda_{n})v^{*}(u;q_{n})-\lambda_{n}(\bar{s}+|u|+\delta)\to v^{*}(u;q).
\]
Hence $v^{*}$ is continuous on $\F\times\Delta T$.
\end{proof}
\section{Virtual implementation without quasi-linear payoffs}\label{OA-app:online quasi-linear}

This section contains the details of Section \ref{sec:quasi-linear}. In each of the three environments below, $X$ is compact and convex and the payoffs are affine; in the last two, a strictly incentive compatible allocation $\chi^{\circ}$ exists.

\emph{Pure conflict.}\quad Suppose that $v=-u$. Fix a mechanism. For a strategy $\pi$ of the principal, let $U(\pi)(t)$ be the payoff of type $t$ from a best response to $\pi$. The mechanism at the belief $q$ is a zero-sum game, so, in each equilibrium, the agent's payoff vector is $U(\pi)$ for a strategy $\pi$ that minimizes $q\cdot U(\pi)$. Let $u$ and $u'$ be the agent's equilibrium payoff vectors at the beliefs $q$ and $q'$. Then $q'\cdot u'\leq q'\cdot u$, and so $u<u'$ is impossible. Hence, a continuous mechanism $m$ such that $m_{a}(q)<m_{a}(q')$ for some beliefs $q$ and $q'$ is not virtually implementable. (Note that the mechanisms in the proof of Proposition \ref{prop:lower} may have such a property.)

\emph{The agent burns money.}\quad Let $X=X_{0}\times[0,B]$, with the payoffs of Section \ref{sec:quasi-linear}. Let $m$ be a continuous mechanism such that each $m(q)$ is the payoff vector of an incentive compatible allocation without burning. The implementing mechanism of Appendix \ref{app:virtual} is changed in two ways. First, the fine is $(1-\epsilon)B$, which is larger than any gain of the agent from the allocation. Second, the principal's report is scored by the allocation. For each type $s$, fix $x^{+}_{s},x^{-}_{s}\in X_{0}$ with $d_{s}=v_{0}(x^{+}_{s},s)-v_{0}(x^{-}_{s},s)>0$, and let $d=\min_{s}d_{s}$. With a small probability $\epsilon'$, the allocation is $x^{+}_{s}$ with probability $\frac{d}{d_{s}}\big(1-\frac{1}{2}|\hat{q}-e_{s}|^{2}\big)$ and $x^{-}_{s}$ otherwise, where $s$ is the agent's reported type, $\hat{q}$ is the principal's reported belief, and $e_{s}$ is the belief that assigns probability $1$ to $s$. If $\epsilon'$ is small relative to $\epsilon$, the truthful report of the type remains strictly dominant. Then, the part of the principal's expected payoff that depends on her report is $-\frac{1}{2}\epsilon'd\,|\hat{q}-q|^{2}$ at the belief $q$, a quadratic scoring rule. The rest of the proof of Theorem \ref{thm:virtual} applies without change.

\emph{Mediator.}\quad Suppose that the mechanism has a third player, who has the same belief $q$ as the principal and whose payoff is a transfer from the principal. The mediator reports a belief $\hat{q}\in Q$, and the agent reports a type $s$. The allocation is $(1-\epsilon)\chi_{\hat{q}}(s)+\epsilon\chi^{\circ}(s)$, and the principal pays the mediator $\epsilon\big(1-\frac{1}{2}|\hat{q}-e_{s}|^{2}\big)\in[0,\epsilon]$. The truthful report of the type is strictly dominant, and the mediator's payment is a quadratic scoring rule, so each of his reports is a point of $Q$ closest to $q$. As in the proof of Theorem \ref{thm:virtual}, the payoffs of the agent and the principal in each equilibrium are close to $m(q)$. The mechanism with a mediator also works under limited liability: it has no fine, the agent receives only the outcomes of the allocations $\chi_{\hat{q}}$ and $\chi^{\circ}$, and the principal's payment to the mediator is at most $\epsilon$.
\section{The upper bound without cheap talk}\label{OA-app:online no cheap talk}

This section describes a status quo game for which the Crossing Lemma and the upper bound of Proposition \ref{prop:upper} fail if the agent cannot send a cheap-talk message (Section \ref{sec:cheap talk}).

There are two types, $1$ and $2$, and a belief $q\in[0,1]$ is the probability of type $2$. A payoff vector is $u=(u(1),u(2))$. In the status quo game, the principal chooses one of six actions $a_{0},\ldots,a_{5}$, and the agent has no choice. The principal's payoff from $a_{k}$ is $-k^{2}$ if the type is $1$ and $10k-k^{2}$ if the type is $2$. The agent's payoff vectors are
\[
a_{0}:(0,2),\quad a_{1}:(1,1),\quad a_{2}:(0,1),\quad a_{3}:(1,0),\quad a_{4}:(1,1),\quad a_{5}:(2,0).
\]
The principal's expected payoff from $a_{k}$ at the belief $q$ is $10kq-k^{2}$. Hence, $a_{k}$ is a best response if and only if $|q-k/5|\leq1/10$, and the principal is indifferent between $a_{k}$ and $a_{k+1}$ at $q=(2k+1)/10$. In particular, $g_{a}(1/2)$ is the segment between $(0,1)$ and $(1,0)$, and the payoff vector $(1,1)$ is a status quo payoff at $q\in[0.1,0.3]\cup[0.7,0.9]$, but not at $q=1/2$.

\begin{figure}[h]
\centering
\begin{tikzpicture}[scale=1.9]
\draw[->,thin] (-0.2,0)--(2.9,0) node[below] {$u(1)$};
\draw[->,thin] (0,-0.2)--(0,2.9) node[left] {$u(2)$};
\fill[bodyfill] (1,1)--(0,1)--(1,0)--cycle;
\draw[wallray] (0,2)--(0,2.8);
\draw[wallray] (2,0)--(2.8,0);
\draw[very thick] (1,1)--(0,1)--(1,0)--cycle;
\draw[wallline] (0,2)--(1,1)--(2,0);
\filldraw (0,2) circle (0.8pt) node[left, font=\footnotesize] {$q\leq0.1$};
\filldraw (2,0) circle (0.8pt) node[below, font=\footnotesize] {$q\geq0.9$};
\filldraw (1,1) circle (0.8pt) node[above right, font=\footnotesize] {$q\in[0.1,0.3]\cup[0.7,0.9]$};
\filldraw (0,1) circle (0.8pt) node[left, font=\footnotesize] {$q\in[0.3,0.5]$};
\filldraw (1,0) circle (0.8pt) node[below, font=\footnotesize] {$q\in[0.5,0.7]$};
\node[font=\footnotesize] at (0.36,0.25) {$q=0.5$};
\filldraw[mechpoint] (0.68,0.68) circle (0.8pt) node[right, font=\footnotesize, mechcolor] {$u$};
\end{tikzpicture}
\caption{Status quo game without cheap talk.}\label{OA-fig:no cheap talk}
\end{figure}
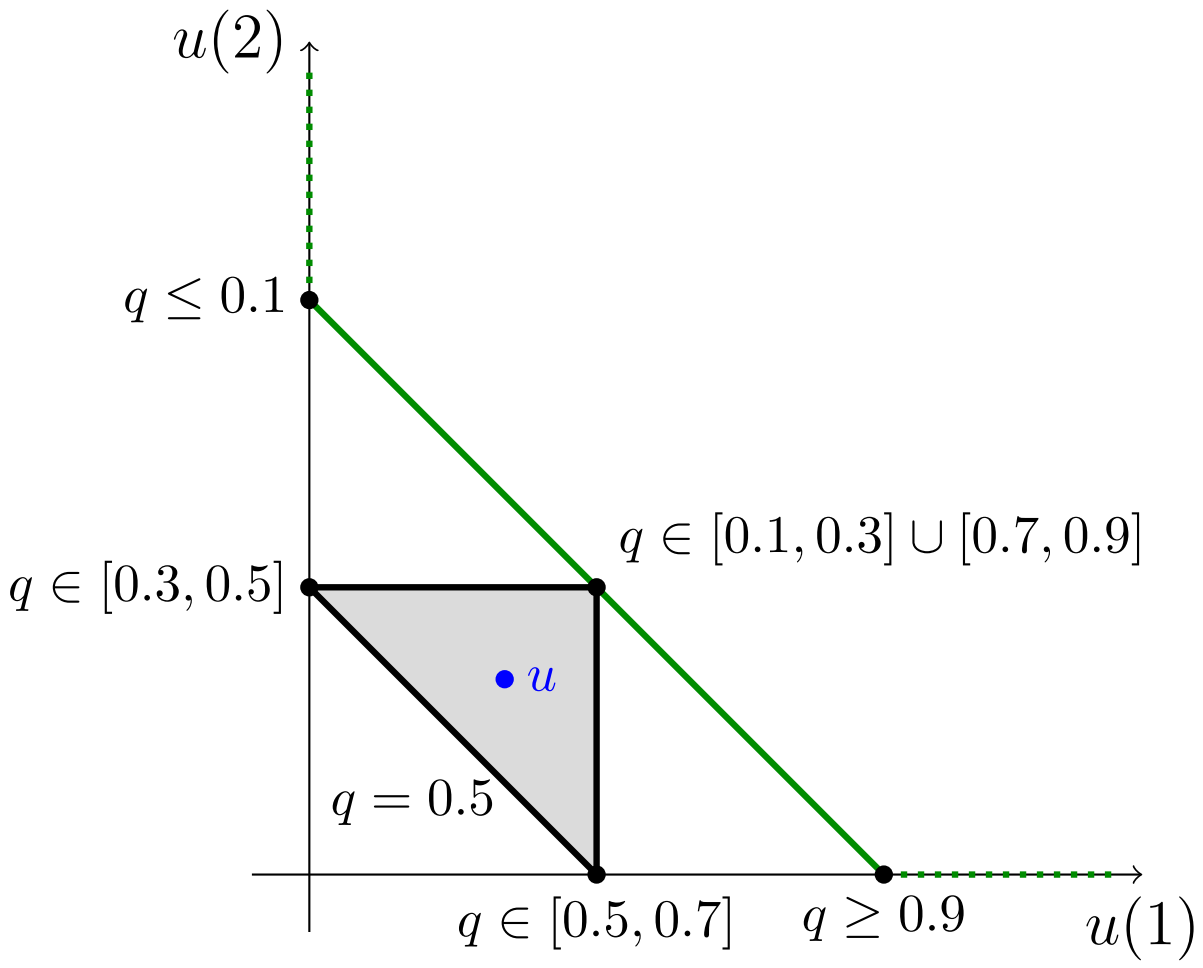

The body of the status quo game is drawn in Figure \ref{OA-fig:no cheap talk}. The wall consists of the \wallcol{} segments from $(0,2)$ to $(1,1)$ and from $(1,1)$ to $(2,0)$, and of two rays. The open triangle with vertices $(1,1)$, $(0,1)$, and $(1,0)$ is disjoint from the body and from the closure of the secure region. Let $p=1/2$, and let $u$ be an element of the triangle, so that $u(1),u(2)<1$ and $u(1)+u(2)>1$. Consider a mechanism that gives the agent the payoff vector $u$ at each belief, for example, a lottery over $a_{1}$, $a_{2}$, and $a_{3}$ that does not depend on the agent's report.

\emph{With cheap talk}, both types can reject and split the belief into $0.2$ and $0.8$, which gives them $(1,1)\geq u$: the set of labels of $(1,1)$ is $[0.1,0.9]\ni p$, as in alternative \ref{cs:reject} of the Crossing Lemma.

\emph{Without cheap talk}, the offer is accepted with probability $1$ in each equilibrium. Suppose that it is rejected with positive probability, and let $q^{R}$ be the belief after a rejection. A type who rejects with positive probability obtains at least $u(t)$ after the rejection. If $q^{R}=1/2$, then both types reject with positive probability, and the status quo payoff vector $(s,1-s)$ is not above $u$ for any $s$. If $q^{R}<1/2$, then type $1$ rejects with positive probability, and the principal chooses among $a_{0}$, $a_{1}$, and $a_{2}$, so type $2$ obtains at least $1>u(2)$ after a rejection. Hence, type $2$ rejects with probability $1$, and $q^{R}\geq1/2$, a contradiction. The case $q^{R}>1/2$ is symmetric. Acceptance by both types is an equilibrium: if a rejection is followed by the belief $1/2$ and the principal chooses $a_{2}$ with probability $s$ such that $1-u(1)\leq s\leq u(2)$, neither type gains by rejecting. Without cheap talk, the set of labels of $(1,1)$ is $[0.1,0.3]\cup[0.7,0.9]$. It is not convex, and none of the alternatives of the Crossing Lemma holds.

The agent's payoff vector in the unique equilibrium outcome lies outside the closure of the secure region. The upper bound fails if the principal prefers such payoff vectors. Without cheap talk, a mechanism that implements an allocation $x\in X$ with the agent's payoff vector $u$, regardless of the agent's report, guarantees the principal her expected payoff from $x$ at the prior. The bound of Proposition \ref{prop:upper} is strictly lower if this payoff is higher than $v^{*}(u';p)$ for each $u'$ in the closure of the secure region, for example, if $X_{0}$ contains an allocation, not available in the status quo game, that gives the agent the payoff vector $u$ and that has a sufficiently high total surplus.

\end{document}